\documentclass[final,3p,times]{elsarticle}

\usepackage{amssymb}
\usepackage{amsmath}
\usepackage{hyperref}
\usepackage{graphbox}
\usepackage{orcidlink}
\usepackage{circuitikz}
\usepackage{calc}
\usepackage{subcaption}
\usetikzlibrary{calc}
\usetikzlibrary{patterns}
\usetikzlibrary{arrows.meta}
\usetikzlibrary{decorations.pathmorphing}
\usepackage[export]{adjustbox}
\usepackage[nameinlink,noabbrev,capitalize]{cleveref}
\usepackage{subcaption}
\usepackage{multirow}
\usepackage{booktabs}
\usepackage{tabularx}
\usepackage[flushleft]{threeparttable}
\hypersetup{colorlinks=true, linkcolor=blue,urlcolor=blue,filecolor=blue,citecolor=red,allcolors=blue}
\usepackage{bm}
\usepackage{soul}
\soulregister\textsuperscript{1}
\usepackage{listings}
\usepackage{xcolor}
\usepackage{diagbox}
\usepackage{lineno}
\usepackage{algorithm}
\usepackage{algpseudocode}
\makeatletter
\let\els@emailauthor\emailauthor
\def\emailauthor#1#2{\els@emailauthor{#1}{\let\orcidlink\@gobble#2\unskip}}
\makeatother

\journal{}

\begin{document}

\begin{frontmatter}



\title{Complex-valued data partitioning for experimental modal analysis with the Loewner Framework} 


\author[label1]{Gabriele Dessena~\orcidlink{0000-0001-7394-9303}\corref{cor1}}
\ead{gdessena@ing.uc3m.es}
\affiliation[label1]{organization={Department of Aerospace Engineering, Universidad Carlos III de Madrid},
             addressline={Av.da de la Universidad 30},
             postcode={28911},
             city={Leganés},
             state={Madrid},
             country={Spain}}

\author[label2]{Marco Civera \orcidlink{0000-0003-0414-7440}}

\affiliation[label2]{organization={Department of Structural, Building and Geotechnical Engineering, Politecnico di Torino},
            addressline={Corso Duca degli Abruzzi 24}, 
            city={Turin},
            postcode={10129}, 
            state={Piedmont},
            country={Italy}}
\author[label1]{Andrés Marcos \orcidlink{0000-0002-0116-6681}}

\begin{abstract}
{Modal parameter identification provides the natural frequencies, damping ratios and mode shapes on which model updating and damage detection are based. The improved Loewner Framework (iLF) extracts them from measured frequency response functions by tangential interpolation. Its current formulation works in real arithmetic: each frequency sample is paired with its complex conjugate, and the resulting pencil has twice the size of the data. This work introduces the complex-valued iLF (C-iLF), which interpolates the measured samples directly, as a complete identification procedure, from the partitioning of the data to the extraction of modal parameters. The C-iLF is compared with five established methods on a six-degree-of-freedom numerical system, under four excitations and five noise levels, and on the Los Alamos eight-degree-of-freedom benchmark under impulse and random excitation. On noise-free data, the C-iLF returns the analytical parameters to numerical precision under impulse excitation and damping ratios within 5\% under random excitation. On the experimental records, its natural frequencies lie within 0.6\% of the published reference under random excitation and its damping ratios within {4.4\%}, the narrowest band of the six methods. These results demonstrate that direct complex-valued interpolation can provide accurate modal estimates with a smaller Loewner pencil.}
\end{abstract}


\begin{highlights}
\item The complex-valued iLF is introduced as a complete modal identification procedure
\item Benchmarked against five methods on a numerical 6-DoF system, four inputs, five noise levels
\item Also validated experimentally on the LANL 8-DoF testbed
\item Identified natural frequencies within {0.6\% of the experimental reference under random excitation}
\end{highlights}


\end{frontmatter}

   

\section{Introduction}
Modal parameter identification is the cornerstone of modern linear structural dynamics. The characterisation of natural frequencies ($\omega_n$ in {rad~s\textsuperscript{-1}} and $f_n$ in Hz), damping ratios ($\zeta_n$), and mode shapes ($\bm{\phi}_n$) is central in many engineering applications, such as the aircraft certification process \cite{DeFlorio2011}, finite element model updating \cite{Dessena2024a}, damage identification and characterisation \cite{Farrar2025}, and even for structural optimisation \cite{Scalia2026}. Thus, there is a need for computationally efficient, robust to measurement noise, and accurate modal parameter identification methods. Modal parameter extraction has always been closely related to the broader field of System Identification (SI), which has led to the development of new and improved SI methods and algorithms \cite{Universiteit2002}. These efforts continue to this date, focusing on computational efficiency \cite{Pasca2022} and uncertainty estimation \cite{Steffensen2025}. 

{Before discussing current trends and methods for modal parameter identification, their classification is recalled.} First, these methods can be classified according to whether they operate in the time or frequency domain. Neither of them can be deemed superior, but typically frequency domain methods are preferred for experimental campaigns where the input and output are known, and the input force is controllable, while the time domain is preferred for cases where the input is unknown or unmeasurable, as is the case for very large structures such as offshore wind turbines \cite{Xu2023}. 

A second classification distinguishes {Experimental Modal Analysis (EMA) from Operational Modal Analysis (OMA)} according to whether the input is known and measured. These are related to the testing setup used, such that the term {EMA} is used when the input is known (usually also controllable) \cite{Maia2009}, while {OMA} refers to the cases where the input is unknown \cite{Brincker2015}. Each of the two presents its respective challenges. In fact, {EMA is now focusing on accurate SI methods} \cite{Steffensen2025}{, down to the propagation of the measurement uncertainty into the {Frequency Response Function (FRF)} estimates themselves \cite{Steffensen2025b}}, while OMA research focuses on accuracy, uncertainty quantification \cite{Kang2023}, {and robustness to atypical observations in the measured records \cite{OConnell2024}}. Nevertheless, this work focuses mainly on EMA, and as such, only its related recent advances will be considered going forward.

The methods in current use for EMA descend from a small number of parametric families. In the time domain, the Least-Squares Complex Exponential (LSCE) method \cite{Brown1979} fits a linear prediction model to the Impulse Response Function (IRF) and remains a reference for impact testing. Subspace methods, such as the Numerical algorithms for (4) subspace state-space System Identification (N4SID) \cite{VanOverschee1994} and their frequency-domain counterpart \cite{McKelvey1996}, estimate a state-space model from block Hankel matrices and support many commercial implementations. In the frequency domain, the Rational Fraction Polynomial (RFP) method \cite{Richardson1985} fits a common-denominator model to the {{FRFs}}. The polyreference Least-Squares Complex Frequency-domain method (pLSCF), commercialised as PolyMAX \cite{Peeters2004}, extends that approach to a right matrix-fraction description, and its clear stabilisation diagrams are the reason for its wide adoption in industrial practice \cite{Universiteit2002}. {The same frequency-domain estimators have also been applied to response-based FRFs, which can return additional local poles and modes for damage localisation \cite{DeCarolis2023}.} Dynamic Mode Decomposition (DMD) \cite{Schmid2010}, introduced for fluid flows, has more recently been used as a data-driven modal estimator that approximates the linear operator advancing the measured response in time{, with an accuracy comparable to that of established EMA estimators when the measurement errors are small \cite{Saito2020}}. All these methods rely on the stabilisation diagram \cite{Wu2025} to select the model order and to separate the physical poles from the computational ones, and on the Modal Assurance Criterion (MAC) \cite{Allemang1982} to measure the consistency of the identified mode shapes $\bm{\phi}_n$ across model orders.

A different route to the same modal model is offered by rational interpolation. The Loewner Framework (LF) \cite{Mayo2007, Antoulas2017} builds a descriptor state-space realisation that interpolates the measured FRF samples tangentially, without any prior parametrisation of numerator and denominator, and reads the model order from the numerical rank of the Loewner pencil. Developed for model-order reduction and for the macromodelling of multiport electrical systems \cite{Lefteriu2010b}, the LF was transferred to structural dynamics by the authors. The transfer covered single-input data first \cite{Dessena2022} and then, in the computationally improved form of the framework (iLF), Multiple-Input Multiple-Output (MIMO) Ground Vibration Test (GVT) data \cite{Dessena2024}. In those works, the complex-valued frequency samples are paired with their conjugates and the Loewner matrices are mapped to real arithmetic, following the practice of the model-reduction literature \cite{Antoulas2017}.
Operating the framework directly on complex-valued data avoids conjugate augmentation and the transformation to real arithmetic. 

This approach was investigated in two earlier studies with complementary scopes. The experimental study in \cite{JanicesChamizo2026} applied the complex-valued iLF {(C-iLF)} to selected channels of the General Dynamics F-16 {GVT}, comparing the identified natural frequencies and damping ratios with literature estimates and examining computational performance. The numerical study in \cite{Dessena2026c} compared real- and complex-valued partitioning on an impulse-excited {10-Degree-of-Freedom (DoF)} system with added measurement noise, assessing the reconstructed FRFs through global fitting measures; the explicit extraction and assessment of modal parameters remained outside its scope. {With respect to both studies, this work also implements an extra stabilisation step of the poles, in which each pole with a positive real part is reflected about the imaginary axis, as explained in} \cref{sec:lf_modal}.

The present work extends these investigations by documenting the complete identification workflow, from data partitioning to modal parameter extraction and screening, and systematically assessing its modal outputs. The comparison addresses natural frequencies, damping ratios, and mode shapes individually, since agreement in the reconstructed FRFs does not by itself establish the accuracy of each modal quantity. 
On a {6-DoF} numerical benchmark with non-uniform masses and stiffnesses and frequency-dependent modal damping, the {C-iLF} is compared with five alternative estimators: N4SID in the frequency domain \cite{VanOverschee1994, McKelvey1996}, DMD \cite{Schmid2010}, pLSCF \cite{Peeters2004}, RFP \cite{Richardson1985}, and the standard real-valued iLF \cite{Dessena2024}. The numerical comparison covers impulse, random, swept-sine and pink-noise excitation, both without added noise and at four finite {Signal-to-Noise Ratios (SNRs)}. 
The same methods are subsequently applied to the impulse and random records of the {Los Alamos National Laboratory (LANL) 8-DoF} benchmark. These comparisons assess the accuracy and computational cost of the complex-valued formulation and identify the conditions under which reliable modal estimates are obtained, together with its limitations. Accordingly, the work pursues three objectives:

\begin{enumerate}
    \item Outline the methodological change introduced by the complex-valued partition of the LF, and the complete extraction workflow built on it;
    \item Show that, across different excitation and noise scenarios, the modal parameters identified by the {C-iLF} are accurate with respect to a numerical benchmark and to {established, industry-standard methods};
    \item Verify that the same accuracy and computational performance hold on an experimental benchmark system.
\end{enumerate}
These objectives are tackled in the remainder of this article, which is organised as follows:
\begin{itemize}
    \item \textit{Loewner Framework for modal analysis}: the tangential interpolation problem, the realisation and the modal extraction of the {C-iLF}, and the data partitioning strategies, in \cref{sec:lf_methodology};
    \item \textit{Numerical case study}: the 6-DoF benchmark on which the {C-iLF} is compared with its standard counterpart and with N4SID, DMD, pLSCF, and RFP under four excitations and five noise levels, in \cref{sec:num_system};
    \item \textit{Experimental case study}: the same comparison on the impulse and random records of the LANL 8-DoF system, {scored against its literature reference}, in \cref{sec:exp_system}.
    \item Finally, the work is closed by the \textit{Conclusions} in \cref{sec:conc}.
\end{itemize}

\section{Loewner Framework for modal analysis\label{sec:lf_methodology}}
The Loewner matrix originates in pure mathematics, where Karl L\"owner introduced it in the 1930s in his study of monotone matrix functions. In this setting, it arises as the divided-difference matrix associated with rational interpolation of matrix-valued data \cite{Lowner1934} as a special form of Cauchy matrix. The construction remained only as a tool of operator theory until Antoulas and co-workers recognised, between the late 1990s and the 2000s, that the Loewner matrix and its shifted counterpart solve the generalised realisation problem: given frequency-domain samples of a transfer function, a descriptor state-space model interpolating the data can be built directly, without any prior parametrisation \cite{Mayo2007}. This result established the LF as a data-driven method for model-order reduction and for the modelling of multi-port electrical systems \cite{Lefteriu2010b, Antoulas2017}.

The authors introduced the LF for the extraction of modal parameters from mechanical systems, first for Single-Input Multiple-Output (SIMO) data \cite{Dessena2022} and subsequently, through the computationally improved iLF, for MIMO GVT data \cite{Dessena2024}. iLF accuracy, noise robustness, and computational efficiency {on} large-scale aerospace structures have, therefore, already been documented. However, at greater scales the transformation step from complex-valued (FRF) data to real entries is computationally expensive. Thus, the complex-valued formulation of the iLF, which removes this transformation to real arithmetic{,} can alleviate this issue.

The complete introduction and validation of the {C-iLF} is the purpose of the present work. Accordingly, this section synthesises the tangential interpolation theory, the LF descriptor state-space realisation, the modal extraction procedure, and the data partitioning strategy with respect to the reference iLF implementation \cite{Dessena2024}. \Cref{sec:lf_interp} states the interpolation problem, \cref{sec:lf_realisation} the realisation and its validation, \cref{sec:lf_modal} the modal extraction, and \cref{sec:lf_partition} the data partitioning methodology.

\subsection{Interpolation via the Loewner matrix\label{sec:lf_interp}}
A set of FRF samples $\mathbf{H}_j = \mathbf{H}(s_j) \in \mathbb{C}^{n_o \times n_i}$ of the transfer function $\mathbf{H}(s)$ of the structure under test is measured at $N$ distinct points $s_j \in \mathbb{C}$ of the Laplace variable, where $n_o$ is the number of outputs and $n_i$ the number of inputs. In EMA, the excitation is real-valued and the response is measured at real frequencies, so the samples lie on the imaginary axis:
\begin{equation}
    s_j = \mathrm{i}\,\omega_j, \qquad \omega_j \in \mathbb{R}^{+}, \qquad j = 1, \ldots, N,
    \label{eq:imag_axis}
\end{equation}
where $\omega_j$ is the frequency in {rad~s\textsuperscript{-1}}\footnote{The implementation accepts frequencies in Hz and the identified poles are then returned in Hz; any consistent frequency unit propagates linearly through the framework.}. The objective is a rational matrix function of minimal order $n$, describing a {Linear Time-Invariant (LTI)} system,
\begin{equation}
    \mathbf{G}(s) = \mathbf{C}\left(s\mathbf{E} - \mathbf{A}\right)^{-1}\mathbf{B},
    \label{eq:rational_target}
\end{equation}
that interpolates the data, where $\mathbf{E}, \mathbf{A} \in \mathbb{C}^{n \times n}$, $\mathbf{B} \in \mathbb{C}^{n \times n_i}$, and $\mathbf{C} \in \mathbb{C}^{n_o \times n}$ are the descriptor state-space matrices defined in \cref{sec:lf_realisation}. Throughout this section, $\mathbf{H}$ denotes the measured FRF and $\mathbf{G}$ the identified rational interpolant. The fitting problem is to make $\mathbf{G}$ match $\mathbf{H}$ on the data.

The $N$ samples are partitioned into two disjoint subsets: a left subset $\{\mu_\alpha\}$, $\alpha = 1, \ldots, N_L$, and a right subset $\{\lambda_\beta\}$, $\beta = 1, \ldots, N_R$, with $N = N_L + N_R$ and $\mu_\alpha \neq \lambda_\beta$ for all pairs. For the interleaved partition adopted here, both subsets span the same frequency {band}, such that the bipartition encodes the two directions of tangential interpolation, as discussed later in \cref{sec:lf_partition}. Requiring the interpolant to match every entry of every sample would impose $N \times n_o n_i$ scalar constraints.
Tangential interpolation replaces the matrix conditions with a row-vector condition at each left sample and a column-vector condition at each right sample.
Each left point $\mu_\alpha$ is assigned a left direction $\mathbf{l}_\alpha \in \mathbb{C}^{n_o}$ and each right point $\lambda_\beta$ a right direction $\mathbf{r}_\beta \in \mathbb{C}^{n_i}$. This results in the following compressed data:
\begin{equation}
    \mathbf{v}_\alpha^{*} = \mathbf{l}_\alpha^{*}\,\mathbf{H}(\mu_\alpha) \in \mathbb{C}^{1 \times n_i},
    \qquad
    \mathbf{w}_\beta = \mathbf{H}(\lambda_\beta)\,\mathbf{r}_\beta \in \mathbb{C}^{n_o},
    \label{eq:tang_data}
\end{equation}
where $(\cdot)^{*}$ denotes the conjugate transpose. The interpolant of \cref{eq:rational_target} is then required to satisfy the left and right tangential conditions
\begin{equation}
    \mathbf{l}_\alpha^{*}\,\mathbf{G}(\mu_\alpha) = \mathbf{v}_\alpha^{*}, \quad \alpha = 1, \ldots, N_L,
    \qquad
    \mathbf{G}(\lambda_\beta)\,\mathbf{r}_\beta = \mathbf{w}_\beta, \quad \beta = 1, \ldots, N_R.
    \label{eq:tang_conditions}
\end{equation}
In the reference implementation, the directions are drawn from a standard normal distribution to obtain generic tangential projections of the SIMO and MIMO data \cite{Mayo2007}. For Single-Input Single-Output (SISO) data, $n_o = n_i = 1$, the directions reduce to scalars and are omitted: the data are used as measured.

The Loewner matrix $\mathbb{L} \in \mathbb{C}^{N_L \times N_R}$ and the shifted Loewner matrix $\mathbb{L}_s \in \mathbb{C}^{N_L \times N_R}$ are built entry-wise from the tangential data as
\begin{equation}
    \mathbb{L}_{\alpha\beta} = \frac{\mathbf{v}_\alpha^{*}\mathbf{r}_\beta - \mathbf{l}_\alpha^{*}\mathbf{w}_\beta}{\mu_\alpha - \lambda_\beta},
    \qquad
    \left[\mathbb{L}_s\right]_{\alpha\beta} = \frac{\mu_\alpha\,\mathbf{v}_\alpha^{*}\mathbf{r}_\beta - \mathbf{l}_\alpha^{*}\mathbf{w}_\beta\,\lambda_\beta}{\mu_\alpha - \lambda_\beta},
    \label{eq:loewner_def}
\end{equation}
where each entry is a scalar because the numerators are inner products of tangential quantities. For SISO data, \cref{eq:loewner_def} reduces to the classical divided-difference form
\begin{equation}
    \mathbb{L}_{\alpha\beta} = \frac{H(\mu_\alpha) - H(\lambda_\beta)}{\mu_\alpha - \lambda_\beta},
    \label{eq:loewner_siso}
\end{equation}
which is the construction studied by L\"owner \cite{Lowner1934}, where the scalar $H$ is the single FRF entry. Retaining the full block data instead of the tangential compression yields a block-partitioned Loewner matrix of dimension $n_o N_L \times n_i N_R$ with blocks $[\mathbb{L}]^{pq}_{\alpha\beta} = \left(H^{pq}(\mu_\alpha) - H^{pq}(\lambda_\beta)\right)/(\mu_\alpha - \lambda_\beta)$, where $H^{pq}$ is the scalar entry of $\mathbf{H}$ in the output row $p \in [1, n_o]$ and the input column $q \in [1, n_i]$; 
this form is valid but requires larger matrices than the tangential construction, and the tangential form of \cref{eq:loewner_def} is used throughout this work.

The property that makes the LF suitable for identification is the rank condition. 
For noise-free data generated by a strictly proper rational system of McMillan degree $n$, and provided both subsets carry sufficient information, the following rank conditions hold:
\begin{equation}
    \operatorname{rank}\left(\zeta^{\mathrm{stab}}\,\mathbb{L} - \mathbb{L}_s\right) =
    \operatorname{rank}\begin{bmatrix}\mathbb{L} & \mathbb{L}_s\end{bmatrix} =
    \operatorname{rank}\begin{bmatrix}\mathbb{L} \\ \mathbb{L}_s\end{bmatrix} = n,
    \qquad \forall\, \zeta^{\mathrm{stab}} \in \{\mu_\alpha\} \cup \{\lambda_\beta\},
    \label{eq:rank_condition}
\end{equation}
{so} the system order is encoded in the numerical rank of the Loewner pencil $(\mathbb{L}_s, \mathbb{L})$ \cite{Mayo2007, Antoulas2017}. 
When $\min(N_L, N_R) > n$, the rank deficit $\min(N_L, N_R) - n$ constitutes redundancy: the surplus data average measurement noise within the {Singular Value Decomposition (SVD)} and sharpen the detection of $n$. 

\subsection{Solving the realisation problem\label{sec:lf_realisation}}
The exactly {determined, minimal-data case}, $N_L = N_R = n$ with noise-free {data,} is presented first because it exposes the structure of the solution. Collect the tangential data:
\begin{equation}
    \mathbb{V} = \begin{bmatrix}\mathbf{v}_1^{*} \\ \vdots \\ \mathbf{v}_{N_L}^{*}\end{bmatrix} \in \mathbb{C}^{N_L \times n_i},
    \qquad
    \mathbb{W} = \begin{bmatrix}\mathbf{w}_1 & \cdots & \mathbf{w}_{N_R}\end{bmatrix} \in \mathbb{C}^{n_o \times N_R}.
    \label{eq:VW_def}
\end{equation}
If the pencil $\mathbb{L}_s - s\,\mathbb{L}$ is regular, then:
\begin{equation}
    \mathbf{E} = -\mathbb{L}, \qquad
    \mathbf{A} = -\mathbb{L}_s, \qquad
    \mathbf{B} = \mathbb{V}, \qquad
    \mathbf{C} = \mathbb{W}
    \label{eq:minimal_realisation}
\end{equation}
is a descriptor realisation of the interpolant, whose transfer function reads
\begin{equation}
    \mathbf{G}(s) = \mathbb{W}\left(\mathbb{L}_s - s\,\mathbb{L}\right)^{-1}\mathbb{V},
    \label{eq:minimal_tf}
\end{equation}
and both sets of tangential conditions in \cref{eq:tang_conditions} hold exactly \cite{Mayo2007}. This construction requires no computation beyond assembling \cref{eq:loewner_def}. It is rarely usable in practice, because experimental data are noisy and the exactly determined pencil offers no redundancy with which to average that noise.

The practical, {redundant-data setting} is $\min(N_L, N_R) \gg n$. Thus, the target model is the descriptor state-space system
\begin{equation}
    \mathbf{E}\dot{\mathbf{x}}(t) = \mathbf{A}\mathbf{x}(t) + \mathbf{B}\mathbf{u}(t),
    \qquad
    \mathbf{y}(t) = \mathbf{C}\mathbf{x}(t) + \mathbf{D}\mathbf{u}(t),
    \label{eq:descriptor_ss}
\end{equation}
where $\mathbf{x}(t) \in \mathbb{C}^{n}$ is the internal state, $\mathbf{u}(t) \in \mathbb{R}^{n_i}$ the input, $\mathbf{y}(t) \in \mathbb{R}^{n_o}$ the output, and the transfer function is $\mathbf{G}(s) = \mathbf{C}(s\mathbf{E} - \mathbf{A})^{-1}\mathbf{B} + \mathbf{D}$. The generalised form, with $\mathbf{E}$ possibly singular, is retained{, since} the projected Loewner matrices below are not guaranteed to yield a full-rank $\mathbf{E}$ matrix, and the descriptor form accommodates this without regularisation{;} the standard form $\mathbf{E} = \mathbf{I}$ remains a special case. 
In the reference implementation, direct feedthrough is assumed to be negligible with respect to the main dynamics in the frequency range of interest, so that $\mathbf{D} = \mathbf{0}$ can be set. This is realistic for most applications \cite{Mayo2007}. If a nonzero high-frequency limit is strictly required, this can be explicitly modelled without  loss of generality for the key concepts of the proposed methodology.
The only detail to consider is that, for \cref{eq:rank_condition}, a constant feedthrough term cancels in $\mathbb{L}$ but still contributes to $\mathbb{L}_s$; these conditions are not assumed here.
The order and projection subspaces are obtained from a single SVD. 
Here, there are two possible choices, which need not be equivalent for noisy data after truncation:
(i) the SVD of $\mathbb{L}$ alone, or (ii) the SVD of the pencil evaluation {$\zeta^{\mathrm{stab}}\,\mathbb{L} - \mathbb{L}_s$} at an interpolation point {$\zeta^{\mathrm{stab}}$}. 
The pencil form is preferred when $\mathbb{L}$ is close to rank deficiency, since it involves both matrices of \cref{eq:rank_condition} \cite{Antoulas2017}. 
The reference implementation computes the SVD of $\mathbb{L}$, which is adequate for the overdetermination levels recommended in \cref{sec:lf_partition}. Thus:
\begin{equation}
    \mathbb{L} = \mathbf{Y}\boldsymbol{\Sigma}\mathbf{X}^{*},
    \label{eq:svd}
\end{equation}
where $\mathbf{Y} \in \mathbb{C}^{N_L \times N_L}$ and $\mathbf{X} \in \mathbb{C}^{N_R \times N_R}$ are unitary and $\boldsymbol{\Sigma} \in \mathbb{R}^{N_L \times N_R}$ carries the singular values $\sigma_1 \geq \sigma_2 \geq \cdots \geq 0$. {The} prescribed model order $n$ determines the truncation of \cref{eq:svd}.

With $n$ selected, the truncated factors $\mathbf{Y}_n \in \mathbb{C}^{N_L \times n}$ and $\mathbf{X}_n \in \mathbb{C}^{N_R \times n}$ (the leading $n$ columns of $\mathbf{Y}$ and $\mathbf{X}$) act as generalised observability and controllability projectors, and the state matrices are assembled as
\begin{equation}
    \mathbf{E} = \mathbf{Y}_n^{*}\,\mathbb{L}\,\mathbf{X}_n, \qquad
    \mathbf{A} = \mathbf{Y}_n^{*}\,\mathbb{L}_s\,\mathbf{X}_n, \qquad
    \mathbf{B} = \mathbf{Y}_n^{*}\,\mathbb{V}, \qquad
    \mathbf{C} = -\mathbb{W}\,\mathbf{X}_n,
    \label{eq:redundant_realisation}
\end{equation}
where $\mathbf{E}, \mathbf{A} \in \mathbb{C}^{n \times n}$, $\mathbf{B} \in \mathbb{C}^{n \times n_i}$, and $\mathbf{C} \in \mathbb{C}^{n_o \times n}$. The sign convention of \cref{eq:redundant_realisation} follows the reference implementation and absorbs the negative signs of \cref{eq:minimal_realisation} into $\mathbf{C}$, so that the transfer function is unchanged.

\subsection{Extraction of the modal parameters \label{sec:lf_modal}}

The modal parameters are obtained from the eigenstructure of the identified pencil. Recall the generalised eigenvalue problem:
\begin{equation}
    \mathbf{A}\mathbf{v}_k = \lambda_k\,\mathbf{E}\mathbf{v}_k, \qquad k = 1, \ldots, n,
    \label{eq:gevp}
\end{equation}
where $\lambda_k \in \mathbb{C}$ is the $k$-th pole and $\mathbf{v}_k \in \mathbb{C}^{n}$ the associated right eigenvector.
The implementation described here first uses a generalised eigensolver operating directly on the pair $(\mathbf{A}, \mathbf{E})$ to check for unstable poles. {Forming} $\mathbf{A}_e = \mathbf{E}^{-1}\mathbf{A}$ explicitly is acceptable only when $\mathbf{E}$ is well conditioned, and a pseudo-inverse (also known as Moore--Penrose inverse)\footnote{{For numerical stability, this approach is preferred} in the reference application
\cite{Dessena2024}, such that $\mathbf{A}_e = \mathbf{E}^{+}\mathbf{A}$.} should replace the inverse otherwise. {When unstable poles are found, the realisation is brought to the standard form and $\mathbf{A}_e$ is diagonalised as $\mathbf{A}_e = \mathbf{Z}\boldsymbol{\Lambda}\mathbf{Z}^{-1}$. Each pole with a positive real part is then reflected about the imaginary axis, such that its real part becomes $-\lvert\operatorname{Re}(\Lambda_{mm})\rvert$ and its imaginary part is unchanged. The reflected poles replace the corresponding diagonal entries $\Lambda_{mm}$ of $\boldsymbol{\Lambda}$ before setting $\mathbf{A} = \boldsymbol{\Lambda}$, with $\mathbf{B}$ and $\mathbf{C}$ transformed accordingly, as detailed in }\cref{alg:modal_extraction}{.}
{For each pole, {$-\operatorname{Re}(\lambda_k)$} is the decay rate in s\textsuperscript{-1} and $\operatorname{Im}(\lambda_k)$ the damped angular frequency in rad~s\textsuperscript{-1}}, from which the modal parameters follow:
\begin{equation}
    \omega_n^k = \left\lvert \lambda_k \right\rvert = \sqrt{\operatorname{Re}(\lambda_k)^2 + \operatorname{Im}(\lambda_k)^2},
    \qquad
    \zeta_k = -\frac{\operatorname{Re}(\lambda_k)}{\left\lvert \lambda_k \right\rvert},
    \qquad
    f_n^k = \frac{\omega_n^k}{2\pi},
    \label{eq:modal_params}
\end{equation}
where $\omega_n^k$ is the natural frequency in {rad~s\textsuperscript{-1}}, $f_n^k$ the natural frequency in Hz, and $\zeta_k$ the dimensionless damping ratio. If the frequency samples are supplied in Hz, the pole magnitudes directly give $f_n^k$ in Hz, and the conversion in \cref{eq:modal_params} is omitted.

The unscaled $\bm{\phi}_n$ of mode $k$ is the output-side image of its eigenvector,
\begin{equation}
    \bm{\phi}_k = \mathbf{C}\mathbf{v}_k \in \mathbb{C}^{n_o},
    \label{eq:mode_shape}
\end{equation}
and the corresponding row of the transformed input matrix, {{$\mathbf{V}_e^{-1}\mathbf{E}^{-1}\mathbf{B}$, where $\mathbf{V}_e$ collects the eigenvectors $\mathbf{v}_k$ column-wise,}} carries the modal participation factors,
describing how the $n_i$ inputs excite mode $k$. The $\bm{\phi}_n$ are complex-valued. {For reporting, each shape} is normalised with respect to its largest-magnitude component. A real-valued representation is obtained by assigning to each component the sign of the cosine of its phase relative to the first output component. This sign-based real representation discards relative phase information and is used for the reported shape comparisons.

{Since the underlying system is real-valued, physical poles are expected to appear in complex conjugate pairs, and the positive-frequency data constrain the member with $\operatorname{Im}(\lambda_k) > 0$. The implementation sorts the poles by increasing magnitude and retains every finite pole with $\operatorname{Im}(\lambda_k) > 0$, one per mode. In the real-valued partition each retained pole has an exact conjugate partner. In the complex-valued partition the realisation is complex rational, so the partner need {not} exist and no pairing is {imposed.}}
The retained modes are then screened by physical plausibility checks using stabilisation diagrams{, including that} $\zeta_n$ must fall within an application-dependent admissible range and $f_n$ within the observable band of the sensors and excitation. 
The complete procedure is summarised in \cref{alg:modal_extraction}.

\begin{algorithm}[!t]
\caption{Modal parameter extraction and screening via the \protect{C-iLF}, as implemented in {\texttt{iLF.m}}. Admissible ranges are indicative and application-dependent.}
\label{alg:modal_extraction}
\begin{algorithmic}[1]
\State \textbf{Input:} $\mathbb{L}, \mathbb{L}_s \in \mathbb{C}^{N_L \times N_R}$, $\mathbb{V} \in \mathbb{C}^{N_L \times n_i}$, $\mathbb{W} \in \mathbb{C}^{n_o \times N_R}$ per \cref{eq:loewner_def,eq:VW_def}; measured $\mathbf{H}(s_j)$, $j = 1, \ldots, N$; candidate orders $\mathcal{K}$; admissible ranges $[\zeta_{\min}, \zeta_{\max}]$, $[f_{\min}, f_{\max}]$
\State \textbf{Output:} per order $k$: poles $\lambda_m$, natural frequencies $f_m$, damping ratios $\zeta_m$, mode shapes $\bm{\phi}_m$, participation factors, fitted FRF $\mathbf{G}(s_j)$
\State $[\mathbf{Y}, \boldsymbol{\Sigma}, \mathbf{X}] \gets \operatorname{svd}(\mathbb{L})$ \Comment{computed once, per \cref{eq:svd}}
\For{$k \in \mathcal{K}$} \Comment{candidate model orders, descending}
    \State $\mathbf{Y}_k \gets \mathbf{Y}(:, 1{:}k)$; \quad $\mathbf{X}_k \gets \mathbf{X}(:, 1{:}k)$
    \State $\mathbf{E} \gets \mathbf{Y}_k^{*}\mathbb{L}\mathbf{X}_k$; \; $\mathbf{A} \gets \mathbf{Y}_k^{*}\mathbb{L}_s\mathbf{X}_k$; \; $\mathbf{B} \gets \mathbf{Y}_k^{*}\mathbb{V}$; \; $\mathbf{C} \gets -\mathbb{W}\mathbf{X}_k$ \Comment{\cref{eq:redundant_realisation}}
    \State solve $\mathbf{A}\mathbf{v} = \lambda\,\mathbf{E}\mathbf{v}$ \Comment{generalised eigensolver on the pair $(\mathbf{A}, \mathbf{E})$, per \cref{eq:gevp}}
    \If{$\operatorname{Re}(\lambda_m) > 0$ for any $m$} \Comment{unphysical poles: stabilise}
        \State $\mathbf{A} \gets \mathbf{E}^{-1}\mathbf{A}$; \; $\mathbf{B} \gets \mathbf{E}^{-1}\mathbf{B}$; \; $\mathbf{E} \gets \mathbf{I}_k$ \Comment{standard form; use pseudo-inverse if $\mathbf{E}$ is singular}
        \State $[\mathbf{Z}, \boldsymbol{\Lambda}] \gets \operatorname{eig}(\mathbf{A})$; \quad 
        $\Lambda_{mm} \gets -\lvert\operatorname{Re}(\Lambda_{mm})\rvert + \mathrm{i}\operatorname{Im}(\Lambda_{mm})$ for $\operatorname{Re}(\Lambda_{mm}) > 0$ \Comment{reflection}
        \State $\mathbf{A} \gets \boldsymbol{\Lambda}$; \; $\mathbf{B} \gets \mathbf{Z}^{-1}\mathbf{B}$; \; $\mathbf{C} \gets \mathbf{C}\mathbf{Z}$ \Comment{consistent diagonal realisation}
        \State log the number and frequencies of reflected poles \Comment{many reflections: revisit $k$, noise, band}
    \EndIf
    \State $[\mathbf{V}_e, \boldsymbol{\Lambda}] \gets \operatorname{eig}(\mathbf{E}^{-1}\mathbf{A})$; sort $\lambda_m$ by ascending $\lvert\lambda_m\rvert$  and reorder the columns of $\mathbf{V}_e$ accordingly
    \State $f_m \gets \lvert\lambda_m\rvert$; \quad $\zeta_m \gets -\operatorname{Re}(\lambda_m)/\lvert\lambda_m\rvert$ \Comment{\cref{eq:modal_params}; $f_m$ in the input frequency unit}
    \State $\bm{\phi}_m \gets$ $m$-th column of $\mathbf{C}\mathbf{V}_e$; \quad participation $\gets$ $m$-th row of {$\mathbf{V}_e^{-1}\mathbf{E}^{-1}\mathbf{B}$} 
    \Comment{\cref{eq:mode_shape}}
    \State normalise $\bm{\phi}_m$ so its largest-magnitude component is unity; realify by the sign of the cosine of the phase relative to the reference (i.e., first output) component; optionally retain the complex-valued $\bm{\phi}_m$ alongside
    \State {retain the finite poles with $\operatorname{Im}(\lambda_m) > 0$} \Comment{{one pole per mode; no pairing imposed}}
    \State $\mathbf{G}(s_j) \gets \mathbf{C}(s_j\mathbf{E} - \mathbf{A})^{-1}\mathbf{B}$ for $j = 1, \ldots, N$ \Comment{fitted FRF, compared against $\mathbf{H}(s_j)$}
\EndFor
\State assemble the stabilisation diagram across $\mathcal{K}$; retain poles consistent in $f_m$ and $\zeta_m$ across orders
\State screen retained poles: $\zeta_m \in [\zeta_{\min}, \zeta_{\max}]$, $f_m \in [f_{\min}, f_{\max}]$, adequate separation from neighbouring modes
\end{algorithmic}
\end{algorithm}

\subsection{Data partitioning in the Loewner Framework}\label{sec:lf_partition}
The left--right partition introduced in \cref{sec:lf_interp} does not need to divide the frequency band into disjoint physical regions. For the interleaved partition adopted here, both subsets span the same band. Left tangential directions probe the output side at the frequencies $\{\mu_\alpha\}$, while right tangential directions probe the input side at $\{\lambda_\beta\}$.  
This lets the interpolant comply with the input--output structure of SIMO and MIMO data with one vector condition per sample.
Nevertheless, the partition is a free parameter of the method. In fact, the assignment of samples to subsets, the ratio $N_L / N_R$, and the arithmetic in which the resulting matrices are represented all affect conditioning and computational cost, and must be treated as methodological choices rather than implementation details.

Three named strategies cover the choices found in practice \cite{Palitta2022}: (i) HALF\&HALF, (ii) ODD\&EVEN (complex), and (iii) ODD\&EVEN (real). In the HALF\&HALF strategy, the samples, ordered by ascending frequency, are split at the midpoint of the band: the first $N/2$ feed one subset and the second $N/2$ the other. {The assignment is intuitive, in line with the notion of} lower and higher mode groups, but requires an explicit boundary choice, concentrates each tangential direction in one half of the band, and is associated with an artificial ill-conditioning of the Loewner matrix that interleaved assignments avoid \cite{Antoulas2017}. In the ODD\&EVEN (complex) strategy, odd-indexed samples feed one subset and even-indexed samples the other,
\begin{equation}
    \{\mu_\alpha\} = \{s_1, s_3, s_5, \ldots\}, \qquad \{\lambda_\beta\} = \{s_2, s_4, s_6, \ldots\},
    \label{eq:interleave}
\end{equation}
so that both subsets cover the full band uniformly, no internal boundary is introduced, and the complex-valued measured data enter the construction of \cref{eq:loewner_def} as they are. The ODD\&EVEN (real) strategy uses the same index assignment, but each sample $s_j = \mathrm{i}\omega_j$ is first paired with its conjugate $-\mathrm{i}\omega_j$ and the augmented pencil is mapped, through a unitary block transformation applied on both sides of $\mathbb{L}$ and $\mathbb{L}_s$, to matrices with real entries \cite{Antoulas2017}.  For the fixed augmented matrices, this transformation preserves their singular values and condition numbers in the spectral norm.

The influence of the partition on the numerical behaviour of the framework is made explicit by the Cauchy-like structure of the Loewner matrix \cite{Palitta2022}. The entrywise definition of \cref{eq:loewner_def} factorises as
\begin{equation}
    \mathbb{L}_{\alpha\beta} = \left[\mathcal{N}\right]_{\alpha\beta}\left[\mathcal{C}\right]_{\alpha\beta},
    \qquad
    \left[\mathcal{N}\right]_{\alpha\beta} = \mathbf{v}_\alpha^{*}\mathbf{r}_\beta - \mathbf{l}_\alpha^{*}\mathbf{w}_\beta,
    \qquad
    \left[\mathcal{C}\right]_{\alpha\beta} = \frac{1}{\mu_\alpha - \lambda_\beta},
    \label{eq:cauchy_factor}
\end{equation}
that is, $\mathbb{L} = \mathcal{N} \circ \mathcal{C}$ is the Hadamard product of a matrix $\mathcal{N} \in \mathbb{C}^{N_L \times N_R}$ of rank at most $n_i + n_o$, assembled from the tangential data, and a Cauchy matrix $\mathcal{C} \in \mathbb{C}^{N_L \times N_R}$ that depends only on the partition. Likewise, $\mathbb{L}$ solves a Sylvester equation whose diagonal coefficient matrices carry the left and right frequencies \cite{Palitta2022}. The magnitude pattern of $\mathbb{L}$, and with it the conditioning of the pencil, is therefore governed by the decay of the Cauchy factor, determined by its partition. Its singular spectrum and conditioning, hence, depend jointly on this factor and on the tangential data.

\begin{figure}[!htbp]
    \centering
    \includegraphics[width=\linewidth]{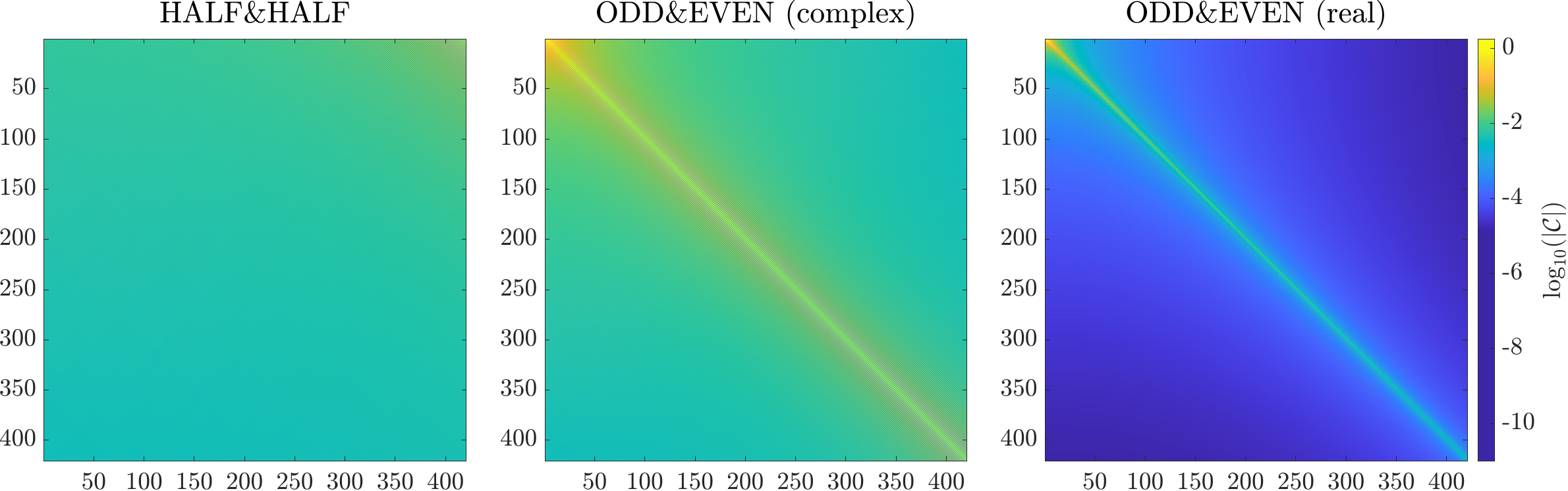}
    \caption{Illustrative Cauchy-type entry-magnitude patterns under the three partition strategies, \protect{rebuilt following the style of} \cite{Palitta2022} (refer to \cref{eq:cauchy_factor}). All plots show the absolute value, on a logarithmic scale, computed for illustration on a set of uniformly spaced \protect{frequencies.} Note that the complex ODD\&EVEN construction in \cite{Palitta2022} includes conjugate samples and therefore differs from the unaugmented complex construction used here.    
    }
    \label{fig:cauchy_partitions}
\end{figure}

\Cref{fig:cauchy_partitions} displays $\log_{10}\lvert\mathcal{C}\rvert$ for the three strategies, and the three patterns are directly linked to the identification behaviour. Under HALF\&HALF, the magnitude concentrates in the corner where the two half-bands meet and the matrix is otherwise nearly flat. The flatness means that the Cauchy factor itself is close to rank deficiency: its singular values decay because of the partition geometry alone, and $\mathbb{L}$ inherits that {decay.}
Since the order selection of \cref{sec:lf_realisation} rests on reading the system order from the singular spectrum of $\mathbb{L}$, under HALF\&HALF, that spectrum confounds partition artefact with physical rank, which is the operational meaning of the artificial ill-conditioning noted above. Under ODD\&EVEN (complex), the magnitude peaks along the diagonal and decays away from it, because interleaving places $\mu_\alpha$ and $\lambda_\alpha$ adjacent in frequency. This means that each left sample interacts most strongly with its immediate frequency neighbours, the Cauchy factor remains of full numerical rank, and the decay of the singular values of $\mathbb{L}$ is traced back to the data rather than to the partition. 

Under ODD\&EVEN (real), the squared frequencies produced by the realifying transformation yield the fastest off-diagonal decay of the three; the off-diagonal content becomes highly compressible, which can benefit the conditioning of the numerical operations on the pencil and explains why the ODD\&EVEN (real) partition has been the customary choice \cite{Palitta2022}. The faster decay does not, however, change what the rank of $\mathbb{L}$ encodes: both ODD\&EVEN variants preserve the fast decay of the diagonal. {This work examines whether the slower off-diagonal decay of the ODD\&EVEN (complex) partition is sufficient for modal parameter extraction from mechanical systems.}

The two ODD\&EVEN variants differ in both their interpolation conditions and the arithmetic used to construct the realisation. The real-valued formulation augments the measured frequency points and FRFs with their complex conjugates and then maps the resulting Loewner matrices to real arithmetic through a unitary coordinate transformation. The conjugate samples do not contain additional independent measurements but introduce the corresponding conjugate interpolation conditions. The coordinate transformation changes the representation of this augmented problem without changing those conditions. In contrast, the complex-valued formulation uses the measured positive-frequency samples directly, without conjugate augmentation or coordinate transformation. 
The construction, realisation, and modal extraction described in \cref{sec:lf_interp,sec:lf_realisation,sec:lf_modal} therefore use complex-valued linear algebra and a smaller Loewner pencil with respect to the realified pencil, its Cauchy factor retains the diagonal decay of \cref{fig:cauchy_partitions}, and conjugate symmetry {is neither imposed during construction nor enforced afterwards. At the modal stage, each mode is represented by its pole with $\operatorname{Im}(\lambda_k) > 0$, without pairing, and the retained poles are screened through the stabilisation steps of }\cref{alg:modal_extraction}.

\section{Numerical case study}
\label{sec:num_system}

\begin{figure}[htbp]
    \centering
    \resizebox{\linewidth}{!}{%
    \begin{tikzpicture}[
        >=Stealth,
        font=\small,
        spring/.style={thick, decorate,
            decoration={zigzag, segment length=5.5pt, amplitude=2.2pt,
                        pre length=4pt, post length=4pt}},
    ]
    \def\nmass{6}      
    \def\massW{1.3}    
    \def\massH{1.0}    
    \def\gapW{1.3}     
    \pgfmathsetmacro{\springY}{0.72*\massH}  
    \pgfmathsetmacro{\damperY}{0.28*\massH}  
    \def\wheelR{0.11}  
    \fill[pattern=north east lines] (-0.16,-0.3) rectangle (0,\massH+0.3);
    \draw[thick] (0,-0.3) -- (0,\massH+0.3);
    \xdef\xcursor{0}
    \foreach \i in {1,...,\nmass} {
        \pgfmathsetmacro{\xprev}{\xcursor}
        \pgfmathsetmacro{\xleft}{\xprev+\gapW}
        \pgfmathsetmacro{\xright}{\xleft+\massW}
        \pgfmathsetmacro{\xcenter}{\xleft+\massW/2}
        \pgfmathsetmacro{\xmid}{(\xprev+\xleft)/2}
        \draw[spring] (\xprev,\springY) -- (\xleft,\springY);
        \node[above] at (\xmid,{\springY+0.13}) {$k_{\i}$};
        \pgfmathsetmacro{\dax}{\xprev+0.32}
        \pgfmathsetmacro{\dbx}{\dax+0.34}
        \pgfmathsetmacro{\dpx}{\dax+0.17}
        \draw (\xprev,\damperY) -- (\dax,\damperY);
        \draw (\dbx,{\damperY+0.2}) -- (\dax,{\damperY+0.2}) -- (\dax,{\damperY-0.2}) -- (\dbx,{\damperY-0.2});
        \draw (\dpx,{\damperY+0.15}) -- (\dpx,{\damperY-0.15});
        \draw (\dpx,\damperY) -- (\xleft,\damperY);
        \node[below] at (\xmid,{\damperY-0.16}) {$c_{\i}$};
        \draw[thick] (\xleft,0) rectangle (\xright,\massH);
        \node at (\xcenter,{\massH/2}) {$m_{\i}$};
        \draw (\xleft+0.28,-\wheelR) circle (\wheelR);
        \draw (\xright-0.28,-\wheelR) circle (\wheelR);
        \draw[->] ({\xcenter-0.35},{\massH+0.55}) -- ({\xcenter+0.35},{\massH+0.55});
        \node[above] at (\xcenter,{\massH+0.55}) {$q_{\i}(t)$};
        \xdef\xcursor{\xright}
    }
    \draw[->, thick]
    ({\gapW+0.15},{\massH+1.15})
    -- ({\gapW+\massW-0.15},{\massH+1.15})
    node[right] {$F_0(t)$};
    \end{tikzpicture}%
    }
    \caption{\protect{6-DoF} lumped mass--spring--damper system  excited by a force $F_0(t)$ applied directly to mass~1.}
    \label{fig:fig1}
\end{figure}
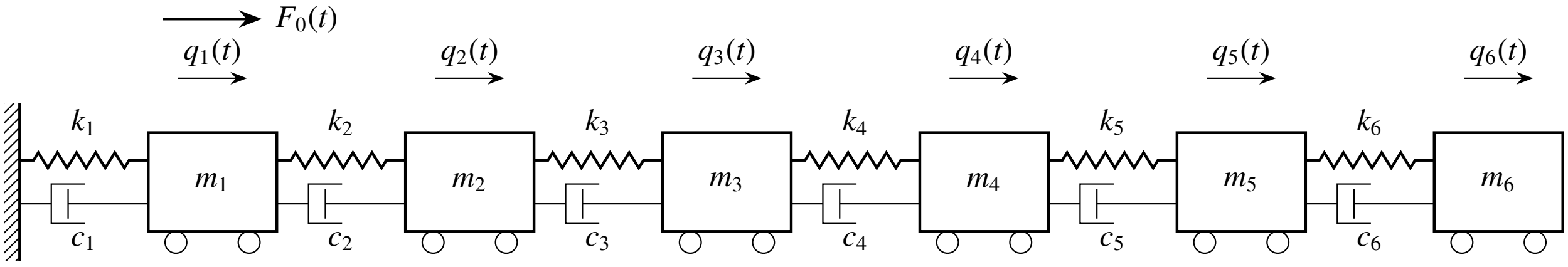

The {C-iLF} of \cref{sec:lf_methodology} is now benchmarked, together with its standard real-partitioned counterpart and four established identification methods, namely N4SID, DMD, pLSCF, and RFP, on a numerical system whose modal properties are known. The benchmark is a {6-DoF} lumped mass-spring-damper system shown in \cref{fig:fig1}. Six masses are connected in series by linear spring-damper pairs, 
the first pair being connected to a fixed support, with the excitation force applied directly to mass~1.

Its equation of motion is:
\begin{equation} 
    \mathbf{M}\,\ddot{\mathbf{q}}(t) + \mathbf{C}_{\mathrm{d}}\,\dot{\mathbf{q}}(t) + \mathbf{K}\,\mathbf{q}(t) = \mathbf{F}_0(t),
    \label{eq:num_eom}
\end{equation}
where $\mathbf{M}$ is the mass matrix, {$\mathbf{q}(t)$} is the vector of absolute displacements of the masses, {$\mathbf{C}_{\mathrm{d}}$} is the damping matrix, $\mathbf{K}$ is the stiffness matrix, and $\mathbf{F}_0(t) \in  \mathbb{R}^{6}$ is the external force vector.

The parameter values are chosen to replicate, at the laboratory scale, the modal signature of a typical lightly damped structure. All six modes fall within the {0--100~Hz} band, with two sub-bands, respectively, including well-separated and some relatively more closely spaced modes, to challenge the ability of the proposed method to resolve neighbouring poles. To this end, six distinct masses, $m_j = \{$10, 12, 9, 14, 8, 11$\}$~kg, and six distinct stiffnesses are defined: ${k}_j = \{$763.06, 1030.13, 625.71, 1182.75, 709.65, 915.68$\}$~{kN~m\textsuperscript{-1}}. The distinct values keep all six modes strictly within the target band ({0--100~Hz}). The resulting mass and stiffness matrices are shown in \cref{eq:num_M,eq:num_K} within \hyperref[app1]{Appendix A}. The damping matrix is proportional:
\begin{equation}
    \mathbf{C}_{\mathrm{d}} = \alpha_R\,\mathbf{M} + \beta_R\,\mathbf{K},
    \qquad
    \alpha_R = 1.5597~\mathrm{s^{-1}},
    \qquad
    \beta_R = 4.1025 \times 10^{-5}~\mathrm{s},
    \label{eq:num_C}
\end{equation}
with the two coefficients obtained from the Rayleigh damping two-point calibration based on the lowest and highest undamped natural frequencies, $\omega_1$ and $\omega_6$, and then scaled so that the interior minimum of the modal damping curve $\zeta(\omega) = \tfrac{1}{2}\left(\alpha_R/\omega + \beta_R\,\omega\right)$ stays at a physically acceptable value. The resulting modal $\zeta_n$ span {0.80--1.30\%}, representative of lightly damped metallic structures. The system $f_n$ {and} $\zeta_n$ are shown in \cref{tab:num_baseline}. The last three modes span barely 15~Hz, so their separation constitutes the deliberate difficulty of the benchmark. For a fair comparison with the identified shapes, the analytical $\bm{\phi}_n$ are mass-normalised and then rescaled to unit maximum absolute amplitude.

\begin{table}[!htbp]
    \centering
    \caption{Analytical modal parameters of the 6-DoF benchmark: \protect{$f_n$ and $\zeta_n$}.}
    \label{tab:num_baseline}
    \begin{tabular}{lcccccc}
        \toprule
        Mode & 1 & 2 & 3 & 4 & 5 & 6 \\
        \midrule
        $f_n$ [Hz]        & 10.70 & 31.47 & 45.94 & 75.52 & 82.38 & 90.00 \\
        $\zeta_n$ [\%]    & 1.298 & 0.800 & 0.862 & 1.138 & 1.212 & 1.298 \\
        \bottomrule
    \end{tabular}
\end{table}

The system response is simulated in the time domain over {$T =$ 60~s} at a sampling frequency {$f_s =$ 512~Hz}, by continuous-time integration of the state-space form of \cref{eq:num_eom}, with the force applied at DoF~1, the driven end of the chain in \cref{fig:fig1}. 
The measured outputs are the absolute accelerations of all six masses (numerically derived from the simulated velocities){, so} the identification operates on a single-input, six-output accelerance dataset, in a SIMO fashion. {Nonetheless, the procedure of \cref{sec:lf_methodology} applies unchanged to MIMO data, for which the tangential directions of \cref{eq:tang_data} are introduced.} Four excitation signals are considered in turn: the impulse, which constitutes the preliminary case of \cref{sec:preexc}, and the random, swept-sine, and pink-noise inputs of \cref{sec:num_other_inputs}. No measurement noise is added in either of those subsections; the noise-contaminated conditions are treated in \cref{sec:num_noise}. All six methods are fed with one and the same FRF estimate, whose estimator depends on the nature of the input and is specified where each input is introduced. Five methods use the FRF directly, restricted to the {1--100~Hz} analysis band\footnote{{The impulse and swept-sine FRFs are full-record spectral ratios of the 60~s record, with a spacing of {1/60~Hz} and 5941 lines in the 1--100~Hz band; retaining every eleventh bin gives 541 lines with spacing {11/60~Hz}. The random and pink-noise $H_1$ estimates, from 4096-sample segments, have a spacing of 0.125~Hz and retain all 793 lines in the same band. No other resampling is applied. }}: pLSCF, RFP, N4SID, and both iLF variants fit the estimate as frequency-domain data. Conversely, DMD, the only time-domain method, requires the IRF, which is recovered from the FRF by inverse Fourier transform and spans 4096 samples (8~s), long enough for the mode with the slowest exponential decay (10.70~Hz, $\zeta =$ {1.30\%}, five-time-constant settling time ${\sim}${5.7~s}) to decay within the window \cite{McKelvey1996}. 
In the figures that follow, the standard {iLF is abbreviated as iLF}\footnote{For comparability, {both} iLF variants are assessed using the same tangential direction seed. For a given frequency grid, the directions are fixed across all noise levels and timing repetitions, such that variation can be attributed solely to partitioning or noise, without reflecting a different random projection. Sensitivity to the tangential direction seed is not assessed here, as it is not relevant for this study.}.

{All six methods are run with MATLAB functions shared in the accompanying data.}\footnote{{Both iLF variants are run with \texttt{iLF.m} (Data file 1), whereas pLSCF, RFP, N4SID, and DMD are run with \texttt{pLSCF\_id.m}, \texttt{RFP\_id.m}, \texttt{n4sid\_fr.m}, and \texttt{DMD\_id.m}, respectively, which are distributed in the folder \texttt{Numerical/lib} of Data file 2; see the }\hyperref[sec:data_availability]{Data availability}{ statement.}} {N4SID uses} frequency-domain input, 20 block rows, unweighted subspace projection, and zero feedthrough; {pLSCF uses} a right matrix-fraction model {with} constant and $1/s^2$ residual terms in the modal fit; and {RFP uses} orthogonal Forsythe polynomials and equal numerator and denominator degrees.
The common order values denote state dimensions for N4SID, DMD, and iLF, and denominator degrees for pLSCF and RFP.
For DMD, the six-channel IRF is arranged into nine delay blocks, followed by the additional two-block snapshot augmentation in \texttt{DMD\_id.m}. Discrete-time eigenvalues {$z$} are converted to continuous-time poles through {$\log(z)/\Delta t$}, and mode shapes are restricted to the first six physical channels.

The reported MAC values are computed from the real-valued mode shape representations returned by the estimators:

\begin{equation}
\operatorname{MAC}(\bm{\phi},\bm{\varphi})
=
\frac{\left|\bm{\phi}^{*}\bm{\varphi}\right|^2}
{(\bm{\phi}^{*}\bm{\phi})(\bm{\varphi}^{*}\bm{\varphi})}
\end{equation}

Rather than committing every estimator to a single, arbitrarily chosen model order, each method is run across orders 12, 14, $\ldots$, 78, 80 and its pole sets are organised into stabilisation diagrams. 
A pole is labelled as {`stable'} when, relative to its closest counterpart in the previous model order, the natural frequency varies by less than 1\%, the damping ratio by less than 5\%, and the MAC between the associated shapes exceeds 0.98. 
Candidate poles must also fall within the 0--100 Hz band, have damping ratios between 0.6\% and 2\% (as a prior physical-informed screening), and at least two other pole occurrences within 0.5 Hz (counted across the remaining model orders), so that isolated computational poles are discarded before they can contaminate the results.
For the noise-free comparisons, a single representative pole is selected manually from each retained stable alignment, preferably at the highest stable order, with its frequency, damping ratio, and associated mode shape.

\subsection{Preliminary excitation case: impulse}\label{sec:preexc}
\begin{figure*}[!htbp]
    \centering
    \includegraphics[width=\textwidth]{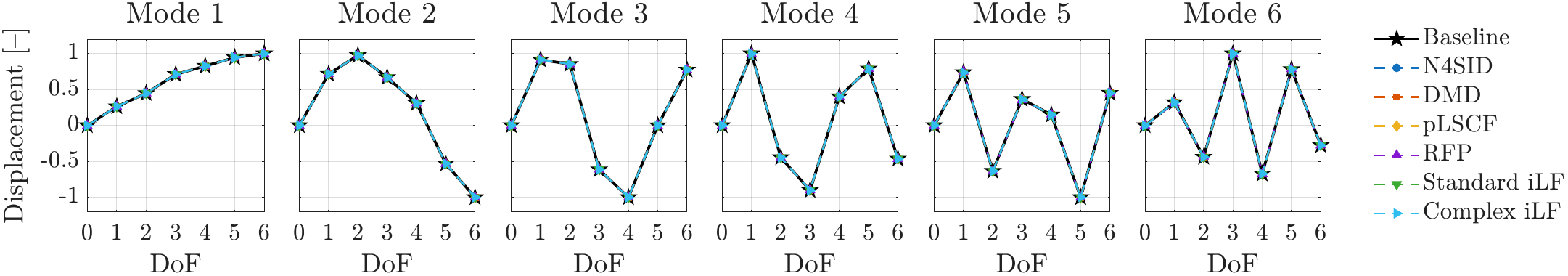}
    \caption{Stabilised \protect{$\bm{\phi}_n$} of the six modes under impulse
    excitation without added noise, per identification method, overlaid
    on the analytical baseline (black). Displacement refers to \textit{normalised modal amplitude}.}
    \label{fig:fig2}
\end{figure*}

\begin{figure*}[!htbp]
    \centering
    \begin{minipage}[t]{0.48\textwidth}
        \centering
        \includegraphics[width=\linewidth]{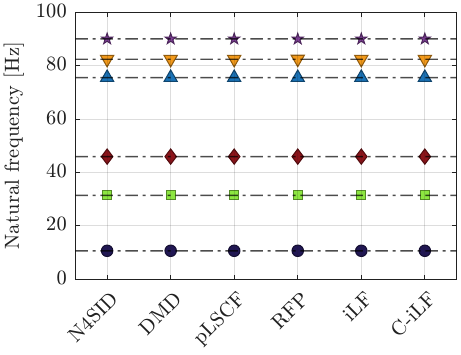}
        \subcaption{}\label{fig:fig3a}
    \end{minipage}\hfill
    \begin{minipage}[t]{0.48\textwidth}
        \centering
        \includegraphics[width=\linewidth]{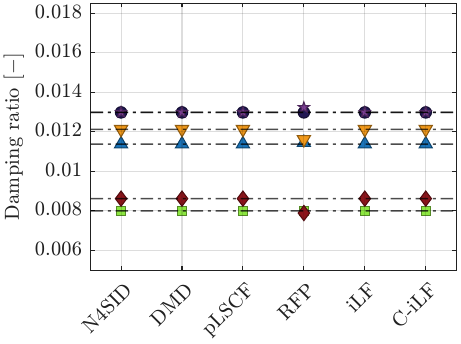}
        \subcaption{}\label{fig:fig3b}
    \end{minipage}\\[6pt]
    \begin{minipage}[t]{0.48\textwidth}
        \centering
        \includegraphics[width=\linewidth]{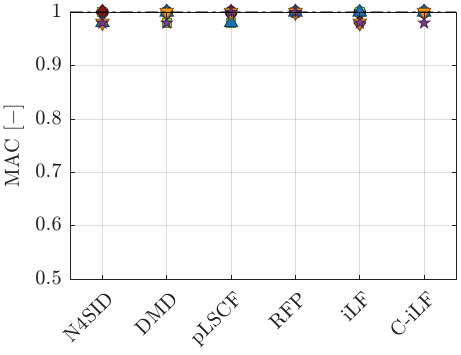}
        \subcaption{}\label{fig:fig3c}
    \end{minipage}\hfill
    \begin{minipage}[t]{0.48\textwidth}
        \centering
        \includegraphics[width=\linewidth]{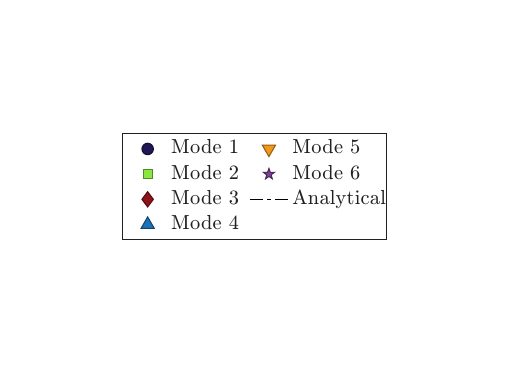}
        \subcaption{}\label{fig:fig3d}
    \end{minipage}
    \caption{Stabilised identification results under impulse excitation without added noise: (a) \protect{$f_n$}, (b) \protect{$\zeta_n$}, and (c) MAC values per mode and method; dash-dotted lines mark the analytical references. (d) Legend common to (a)--(c).}
    \label{fig:fig3}
\end{figure*}

The preliminary excitation is a single-sample force pulse with a peak of 5~N, applied at DoF~1 in the second sample of the 60~s record, with all other input samples zeroed. The nominal impulse is {5/512 $\simeq$ 0.00977~N~s}.
Because the record is deterministic and fully observed, the one-sided accelerance FRF is computed as the ratio of the full-record output and input spectra, without windowing or averaging, and is therefore exact to numerical precision. It {is} worth noting that it carries neither leakage nor averaging bias, so that whatever error remains is attributable to the estimator alone. This case is examined first, and in greater depth than its companions, because it defines the reference accuracy of each method before the input-dependent effects of \cref{sec:num_other_inputs} are introduced. Across the six methods, for illustrative purposes only, the retained poles are selected at order 80 for every mode of N4SID, DMD, pLSCF, and the standard iLF, at orders 70 to 80 for the {C-iLF}, and at orders 46 to 80 for the RFP; therefore, all methods operate far above the minimal order of 12, at which the halving of the tangential constraints in the complex-valued partition (\cref{sec:lf_partition}) could bind. The outcome is reported in two figures. \Cref{fig:fig2} overlays, mode by mode, the stabilised shapes of all six methods on the analytical baseline, each curve sign-aligned to the baseline and normalised to unit maximum amplitude, whereas \cref{fig:fig3} condenses the corresponding quantitative picture into three panels, namely natural frequency, damping ratio, and MAC per mode and method, with the analytical values marked by dash-dotted lines and the legend common to the three panels placed in the fourth. The same four-panel layout is reused for every excitation of \cref{sec:num_other_inputs}.

All six methods recover all six modes, including the relatively closely spaced triplet above 75 Hz, and their overlays in \cref{fig:fig2} coincide with the baseline at every degree of freedom: every method--mode pairing returns a MAC of 1 to four decimal places, with the sole exception of the RFP on modes 5 and 6, at 0.9999. The shapes of the upper triplet, whose nodes migrate by a single degree of freedom from one mode to the next, are resolved without any visible mixing between neighbours, so the residue directions returned by the interpolation-based, subspace, and polynomial estimators are equivalent on noiseless data.

Five of the six methods, the C-iLF among them, reproduce the analytical baseline to numerical precision, with frequency deviations below 0.001\%, damping deviations below 0.01\%, and MAC values of 1 on every mode, so that their markers in \cref{fig:fig3} sit on the analytical lines. The single exception is the RFP, whose damping estimates in \cref{fig:fig3b} deviate by -8.47\% on mode 3, -4.23\% on mode 5, and 1.90\% on mode 6, while its $f_n$ ($\leq$ 0.084\%) and $\bm{\phi}_n$ (MAC $\geq$ 0.9999) remain accurate. Hence, on this noise-free dataset, the C-iLF is indistinguishable from the standard iLF, N4SID, DMD, and pLSCF. So, the input-dependent results of \cref{sec:num_other_inputs} must be read against this common reference.

The accuracy just described must be weighed against its computational cost. To this end, \cref{tab:num_timing} reports the median wall-clock time, over ten repetitions on the same workstation\footnote{{The workstation runs MATLAB 2025b in batch mode on Windows 11 and has 2x Intel(R) Xeon(R) CPU E5-2673 v4 @ 2.30GHz CPUs with {288 GB} of RAM across 11 modules}.}, of the complete 35-order identification sweep for each method and each of the four noise-free inputs, the three alternative inputs being introduced in \cref{sec:num_other_inputs}.

\begin{table}[!htbp]
    \centering
    \caption{Median wall-clock time, over ten repetitions, of the
    complete 35-order identification sweep per method and input signal,
    without added noise.    }
    \label{tab:num_timing}
    \begin{threeparttable}
    \begin{tabular}{lcccc}
        \toprule
        & \multicolumn{4}{c}{Time to identification [s]} \\
        \cmidrule(lr){2-5}
        Method & Impulse & Random & Swept sine & Pink \\
        \midrule
        N4SID\              & 4.43  & 6.26  & 6.49  & 6.25  \\
        DMD               & 1.53  & 1.47  & 1.37  & 1.58  \\
        pLSCF               & 0.54  & 0.56  & 0.46  & 0.57  \\
        RFP                & 2.27  & 3.18  & 2.25  & 3.18  \\
        Standard iLF        & 1.13  & 1.62  & 1.19  & 1.64  \\
        C-iLF                & 1.12  & 1.53  & 1.21  & 1.54  \\
        \bottomrule
    \end{tabular}
      \begin{tablenotes}
      \small
      \item[] All timings exclude stabilisation and pole selection.\end{tablenotes}
  \end{threeparttable}
\end{table}

The ranking in \cref{tab:num_timing} depends on the input. Under impulse excitation pLSCF completes the sweep in {0.54~s}, the two iLF variants in {1.12--1.13~s}, DMD in {1.53~s}, the RFP in {2.27~s}, and N4SID in {4.43~s}. Under random excitation, DMD is slightly faster than both iLF variants; under pink noise, its time lies between them.
The complex-valued formulation is at least as fast as the standard on three of the four inputs, as expected from the omission of the real congruence transformation of \cref{sec:lf_partition}. Thus, under impulse excitation the {C-iLF} combines baseline-exact modal parameters with a time to identification bettered only by pLSCF, and this pairing of accuracy and cost is the reference against which the remaining inputs are read.

\begin{figure*}[!htbp]
    \centering
    \includegraphics[width=\textwidth]{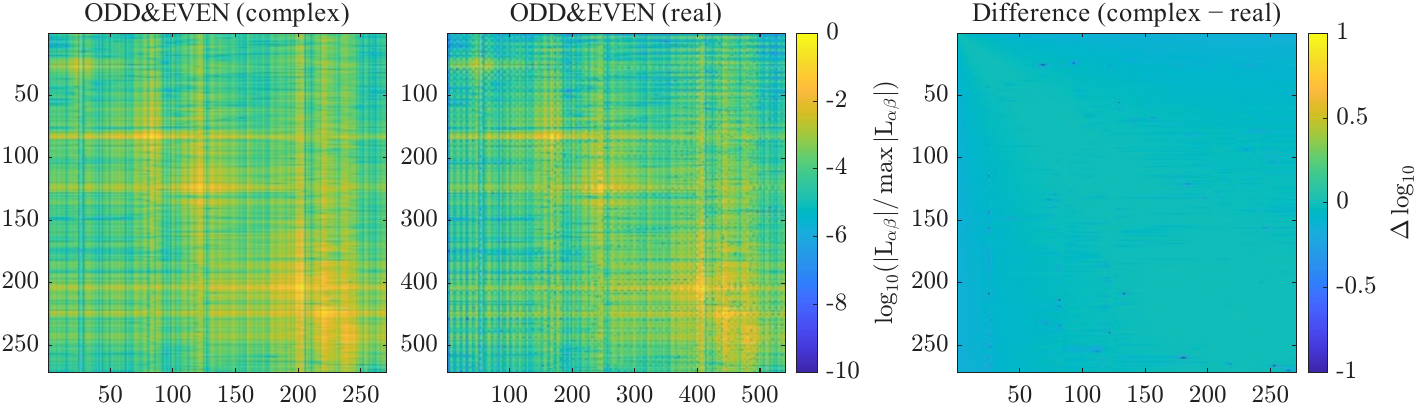}
    \caption{{Absolute value, on a logarithmic scale and normalised to its maximum, of the entries of the Loewner matrix of the noise-free impulse FRF of the 6-DoF benchmark under the ODD\&EVEN (complex) and ODD\&EVEN (real) partitions, with the same tangential directions, and their difference, the real matrix being reduced to the Frobenius norm of its \protect{2 $\times$ 2} blocks.}}
    \label{fig:loewner_maps}
\end{figure*}

{\Cref{fig:loewner_maps} repeats the magnitude map of \cref{fig:cauchy_partitions} on the Loewner matrix of the noise-free impulse FRF, built with the same tangential directions under the two ODD\&EVEN partitions. The complex matrix is {271 $\times$ 270} and the real one {542 $\times$ 540}. Once the latter is reduced to the norms of its {2 $\times$ 2} blocks, the two patterns agree within 0.1 decade on 86\% of the entries and within 0.2 decades on 99.5\%, so the realification doubles the size of the pencil without altering its magnitude structure. The singular values confirm it: the twelfth normalised singular value is {8.8 $\times$ 10\textsuperscript{-8}} for the complex matrix and {9.4 $\times$ 10\textsuperscript{-2}} for the real one. The two spectra fall below {10\textsuperscript{-10}} at {indices 15 and 19, respectively,} so the order of the six-mode system is read at least as sharply from the complex pencil.}

\subsection{Excitation type effects}
\label{sec:num_other_inputs}

Whether the reference accuracy of \cref{sec:preexc} survives a change of input is examined next. Three further excitations, sharing the {60~s} record length, the {512~Hz} sampling rate, and the DoF-1 excitation {point,} are considered:
\begin{enumerate}
    \item \textbf{Broadband random forcing}, mimicking a modal shaker input, in the form of band-limited (0--120~Hz, i.e. extending beyond the analysis band so that no in-band mode sits at the edge of the input spectrum) white Gaussian noise with a root-mean-square {(RMS)} amplitude of 5~N;  
    \item A \textbf{linear swept sine} from 0 to 120 Hz spanning the full record and rescaled to the same {RMS} amplitude;\item 
    \textbf{Pink noise} (1$/f$) with the same RMS amplitude and frequency band as the random input in item {1.}
\end{enumerate}

\begin{figure*}[!htbp]
    \centering
    \begin{minipage}[t]{0.48\textwidth}
        \centering
        \includegraphics[width=\linewidth]{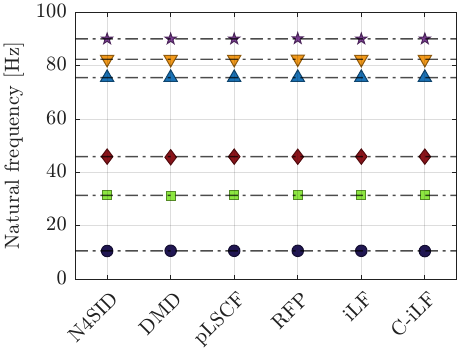}
        \subcaption{}\label{fig:fig4a}
    \end{minipage}\hfill
    \begin{minipage}[t]{0.48\textwidth}
        \centering
        \includegraphics[width=\linewidth]{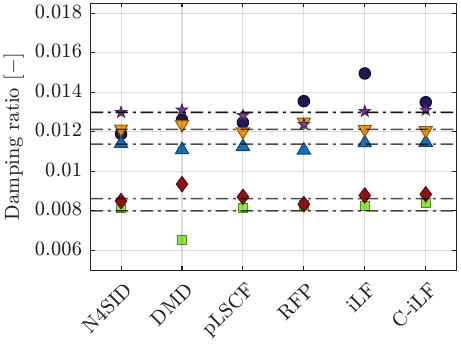}
        \subcaption{}\label{fig:fig4b}
    \end{minipage}\\[6pt]
    \begin{minipage}[t]{0.48\textwidth}
        \centering
        \includegraphics[width=\linewidth]{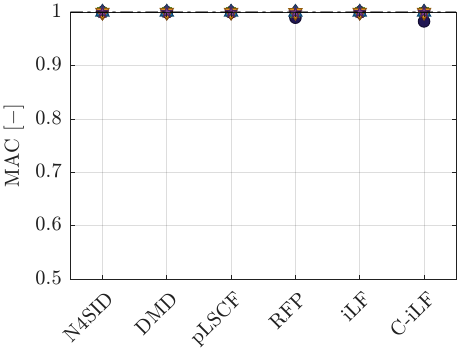}
        \subcaption{}\label{fig:fig4c}
    \end{minipage}\hfill
    \begin{minipage}[t]{0.48\textwidth}
        \centering
        \includegraphics[width=\linewidth]{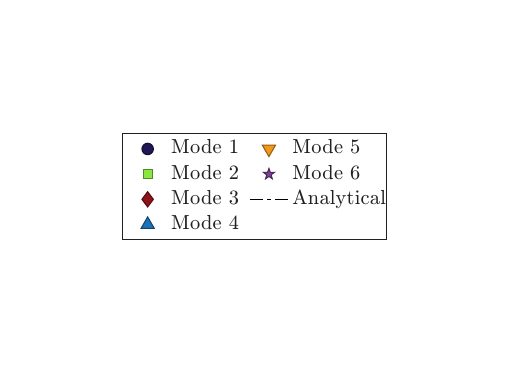}
        \subcaption{}\label{fig:fig4d}
    \end{minipage}
    \caption{Stabilised identification results under random excitation without added noise: (a) \protect{$f_n$}, (b) \protect{$\zeta_n$}, and (c) MAC values per mode and method; dash-dotted lines mark the analytical references. (d) Legend common to (a)--(c).}
    \label{fig:fig4}
\end{figure*}

\begin{figure*}[!htbp]
    \centering
    \begin{minipage}[t]{0.48\textwidth}
        \centering
        \includegraphics[width=\linewidth]{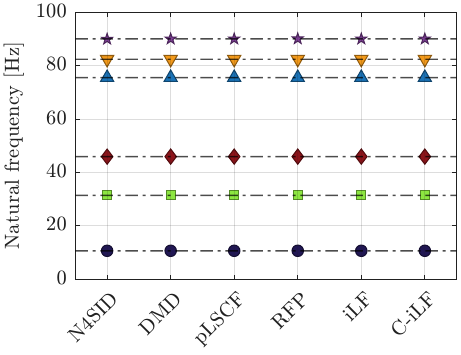}
        \subcaption{}\label{fig:fig5a}
    \end{minipage}\hfill
    \begin{minipage}[t]{0.48\textwidth}
        \centering
        \includegraphics[width=\linewidth]{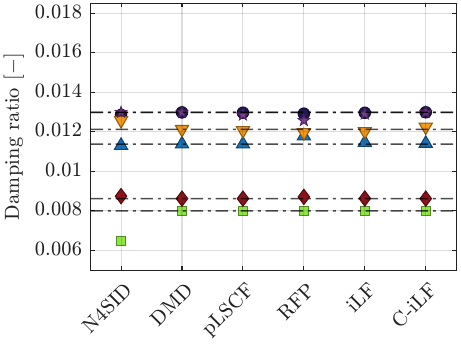}
        \subcaption{}\label{fig:fig5b}
    \end{minipage}\\[6pt]
    \begin{minipage}[t]{0.48\textwidth}
        \centering
        \includegraphics[width=\linewidth]{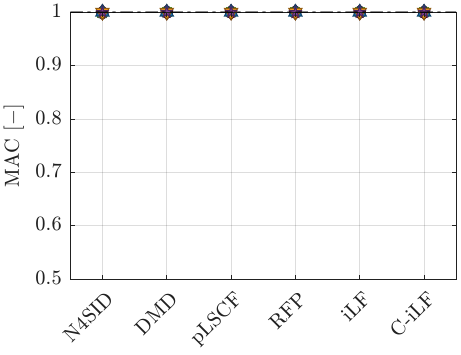}
        \subcaption{}\label{fig:fig5c}
    \end{minipage}\hfill
    \begin{minipage}[t]{0.48\textwidth}
        \centering
        \includegraphics[width=\linewidth]{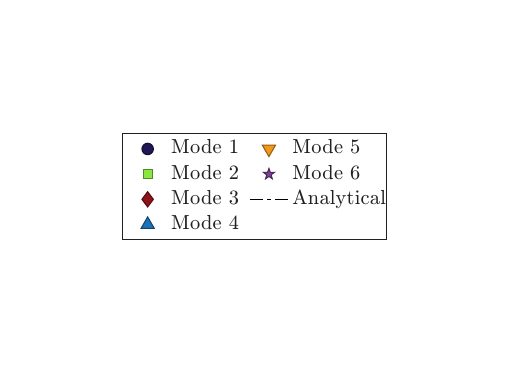}
        \subcaption{}\label{fig:fig5d}
    \end{minipage}
    \caption{Stabilised identification results under swept-sine excitation without added noise: (a) \protect{$f_n$}, (b) \protect{$\zeta_n$}, and (c) MAC values per mode and method; dash-dotted lines mark the analytical references. (d) Legend common to (a)--(c).}
    \label{fig:fig5}
\end{figure*}

\begin{figure*}[!htbp]
    \centering
    \begin{minipage}[t]{0.48\textwidth}
        \centering
        \includegraphics[width=\linewidth]{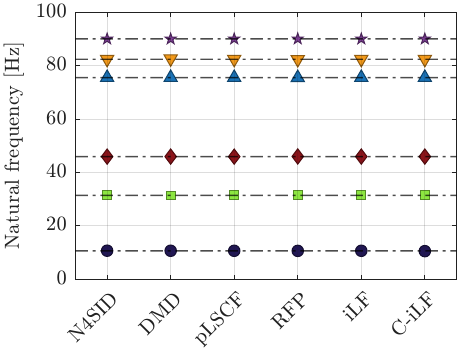}
        \subcaption{}\label{fig:fig6a}
    \end{minipage}\hfill
    \begin{minipage}[t]{0.48\textwidth}
        \centering
        \includegraphics[width=\linewidth]{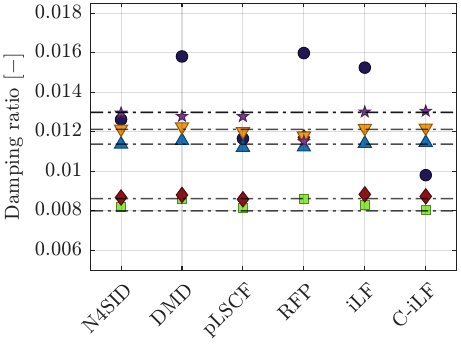}
        \subcaption{}\label{fig:fig6b}
    \end{minipage}\\[6pt]
    \begin{minipage}[t]{0.48\textwidth}
        \centering
        \includegraphics[width=\linewidth]{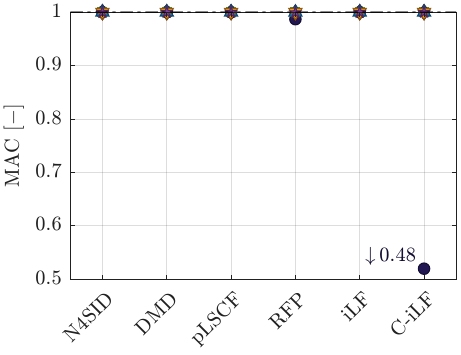}
        \subcaption{}\label{fig:fig6c}
    \end{minipage}\hfill
    \begin{minipage}[t]{0.48\textwidth}
        \centering
        \includegraphics[width=\linewidth]{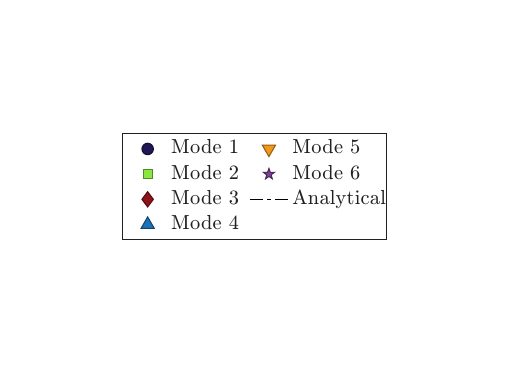}
        \subcaption{}\label{fig:fig6d}
    \end{minipage}
    \caption{Stabilised identification results under pink-noise excitation without added noise: (a) \protect{$f_n$}, (b) \protect{$\zeta_n$}, and (c) MAC values per mode and method; dash-dotted lines mark the analytical references{; a value outside the plotted range is drawn at the edge of the panel, with its value and an arrow pointing out of the range}. (d) Legend common to (a)--(c).}
    \label{fig:fig6}
\end{figure*}

The swept-sine {FRF} is a full-record spectral ratio like the impulse one, whereas the random and pink-noise FRFs are obtained with the $H_1$ estimator, using Hanning-windowed segments of 4096 samples (8~s) with 50\% overlap, which yields approximately 14 averages over the 60~s record. The identification and stabilisation then proceed exactly as before, and the result for each input is condensed into the same four-panel format as \cref{fig:fig3}: the random case in \cref{fig:fig4}, the swept-sine case in \cref{fig:fig5}, and the pink-noise case in \cref{fig:fig6}. The random case comes first, because broadband stochastic excitation processed through the $H_1$ estimator mirrors the conditions of routine laboratory and operational testing most closely; the swept sine follows as a deterministic counterpart that isolates the effect of the input spectrum from that of the estimator, and pink noise closes the sequence as the input with the least energy in the upper half of the band. Across the three inputs, the curated poles are selected at orders between 30 and 80, most frequently between 74 and 80, so that the minimal order of 12 is once again far below the operating range.
Comparisons across excitation types therefore include changes in FRF estimation and, for DMD, IRF reconstruction, as well as changes in excitation.

All six methods recover all six modes under random excitation, and the $f_n$ in \cref{fig:fig4a} cluster on the analytical lines: on modes 2 to 6 no method deviates by more than {0.55\%}, and {the C-iLF is among the most accurate} in this case, within 0.022\% on every one of the five. 
All methods are within 1.08\% of the {analytical} $f_n$.
Regarding $\zeta_n$, as \cref{fig:fig4b} shows, the methods are separated sharply. Only three of the six, namely pLSCF, RFP, and the C-iLF, keep the relative damping error below 5\% on every mode, and the C-iLF does so with a worst case of 4.84\%. Conversely, N4SID (-8.4\%) and the standard iLF (15.2\%) exceed the {5\%} bound on the {first mode}, while DMD deviates by -18.5\% and +8.5\% on modes 2 and 3. The MAC panel in \cref{fig:fig4c} departs, {negligibly}, from unity only at the RFP and C-iLF-identified first mode, at {0.99 and 0.98}. Thus, the random input, unlike the impulse, discriminates between the methods, and it does so through the damping, on which the {C-iLF} outperforms its standard counterpart by a factor of {nearly four on the first mode (3.96\% against 15.2\%) and of about three on the worst case over the six modes (4.84\% against 15.2\%)}.

The swept-sine record, processed without averaging like the impulse, yields in \cref{fig:fig5} a picture comparable to \cref{fig:fig3}. The $f_n$ of every method in \cref{fig:fig5a} lie within 0.084\% of the baseline on all six modes, and the MAC values in \cref{fig:fig5c} stay at or above 0.998. As shown in \cref{fig:fig5b}, the largest deviation is found, again, for $\zeta_n$. DMD reproduces the baseline to very high precision (damping deviations always below 0.055\%), the two iLF variants hold every damping error below 1\%, with the {C-iLF} peaking at {+0.96\%} on mode 5, and pLSCF and RFP stay within 1.03\% and 3.56\%, respectively. Conversely, N4SID understates the mode-2 damping by 19.2\%, the largest single error {on a noise-free deterministic input, although} $f_2$ and $\bm{\phi}_2$ remain accurate. 
Because the swept-sine FRF, like the impulse one, is free of leakage and averaging bias, the N4SID excursion cannot be attributed to the estimator. 
It reflects instead the sensitivity of the subspace realisation to the uneven energy distribution of the chirp across the band, to which the interpolation-based methods, which weigh every spectral line equally, are insensitive. 
{In addition, the improved accuracy of the DMD} in $\zeta_n$ identification is linked to the fact that a direct inverse Fourier transform of a {swept-sine} spectrum yields, numerically, a perfect IRF.

Pink noise is the most demanding of the four inputs, and the error again concentrates on the first mode. In \cref{fig:fig6a}, every method locates modes 2 to 6 within 0.33\%, and the only frequency deviation above that value is the -1.30\% of the C-iLF on $f_1$. The damping estimate of that mode, in \cref{fig:fig6b}, scatters across all the methods: only N4SID stays within 5\% (-2.8\%), while pLSCF reaches -10.2\%, the standard iLF 17.4\%, DMD 21.8\%, RFP 23.1\%, and the C-iLF {-24.4\%}. On modes 2 to 6, by contrast, the C-iLF is the most accurate method of all, with damping errors below 1.31\% and MAC values of 1, whereas the RFP also misses mode 3 by 35.8\% and mode 6 by -11.3\%. On the first mode, however, the C-iLF also returns a $\bm{\phi}_n$ whose MAC against the baseline drops to 0.48, at the lower edge of \cref{fig:fig6c}. 

Taken together, the four noise-free scenarios shed light on {the merits and limitations of the methods.} On the full-record deterministic inputs, near-exactness is the norm and the RFP and N4SID supply the exceptions, whereas on the two $H_1$-estimated inputs the damping of the first mode becomes the discriminating quantity, and there the C-iLF meets the {5\%} bound under random excitation and shares the general failure under pink noise. The complex-valued formulation therefore inherits the accuracy of its standard counterpart wherever the data resolve the modes, and improves on it where the $H_1$ estimate is leakage-affected.

\subsection{Effects of measurement noise}
\label{sec:num_noise}

Additive measurement noise is the second departure from ideal data considered, and therefore the entire identification routine is repeated with white Gaussian noise injected independently into the input and each of the six outputs at {{SNRs}} of 60, 40, 25, and 10 dB. {In this sense, the 10 dB level is a severely noisy case and the 60 dB level a low-noise one;} {a standard experimental measurement campaign with a well-excited structure usually lies within the 20 to 30 dB SNR range.}
{For each input or output channel separately, the SNR is defined from the mean-square values of the noise-free signal and of the added noise over the full 60~s record, free decay included. The noise RMS of a channel is therefore its full-record RMS divided by $10^{\mathrm{SNR}/20}$, without in-band or active-window normalisation, and each condition uses one noise realisation.}

\begin{figure*}[!htbp]
    \centering
    \begin{minipage}[t]{0.32\textwidth}
        \centering
        \includegraphics[width=\linewidth]{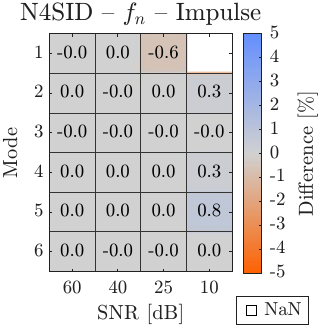}
        \subcaption{}\label{fig:fig7a}
    \end{minipage}\hfill
    \begin{minipage}[t]{0.32\textwidth}
        \centering
        \includegraphics[width=\linewidth]{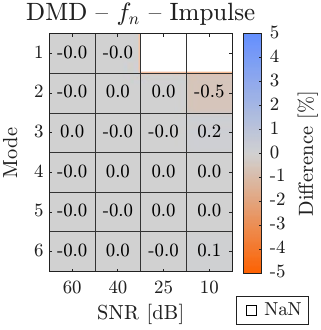}
        \subcaption{}\label{fig:fig7b}
    \end{minipage}\hfill
    \begin{minipage}[t]{0.32\textwidth}
        \centering
        \includegraphics[width=\linewidth]{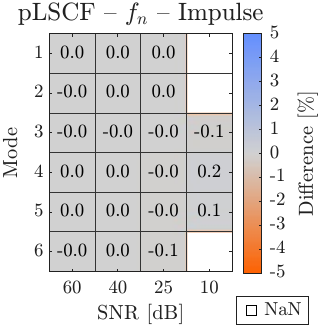}
        \subcaption{}\label{fig:fig7c}
    \end{minipage}\\[6pt]
    \begin{minipage}[t]{0.32\textwidth}
        \centering
        \includegraphics[width=\linewidth]{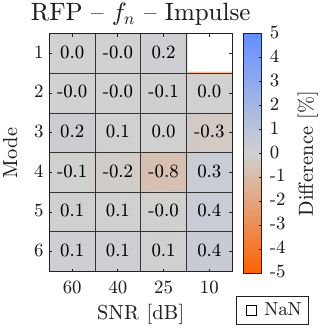}
        \subcaption{}\label{fig:fig7d}
    \end{minipage}\hfill
    \begin{minipage}[t]{0.32\textwidth}
        \centering
        \includegraphics[width=\linewidth]{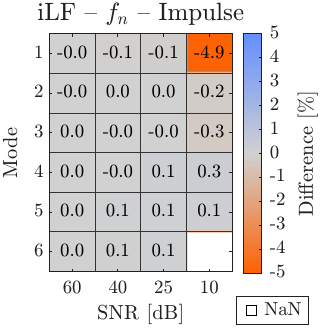}
        \subcaption{}\label{fig:fig7e}
    \end{minipage}\hfill
    \begin{minipage}[t]{0.32\textwidth}
        \centering
        \includegraphics[width=\linewidth]{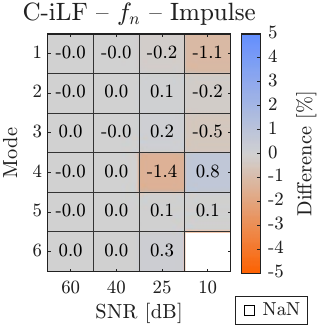}
        \subcaption{}\label{fig:fig7f}
    \end{minipage}
    \caption{Impulse excitation: \protect{signed} relative $f_n$ deviation of each tracked mode {from its analytical value}, in per cent, per SNR level, for (a) N4SID, (b) DMD, (c) pLSCF, (d) RFP, (e) standard iLF, (f) C-iLF; {white cells mark modes no longer recovered}.}
    \label{fig:fig7}
\end{figure*}

\begin{figure*}[!htbp]
    \centering
    \begin{minipage}[t]{0.32\textwidth}
        \centering
        \includegraphics[width=\linewidth]{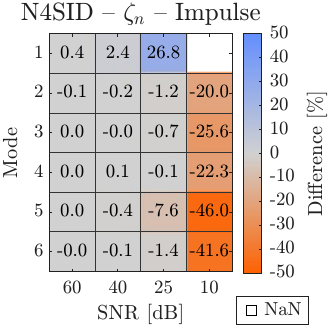}
        \subcaption{}\label{fig:fig8a}
    \end{minipage}\hfill
    \begin{minipage}[t]{0.32\textwidth}
        \centering
        \includegraphics[width=\linewidth]{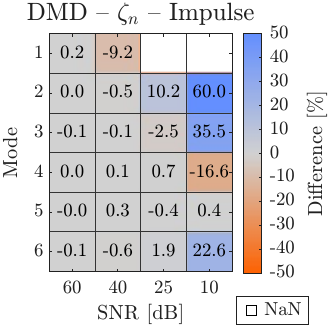}
        \subcaption{}\label{fig:fig8b}
    \end{minipage}\hfill
    \begin{minipage}[t]{0.32\textwidth}
        \centering
        \includegraphics[width=\linewidth]{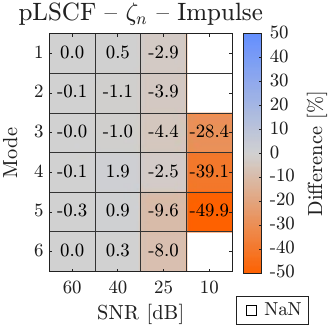}
        \subcaption{}\label{fig:fig8c}
    \end{minipage}\\[6pt]
    \begin{minipage}[t]{0.32\textwidth}
        \centering
        \includegraphics[width=\linewidth]{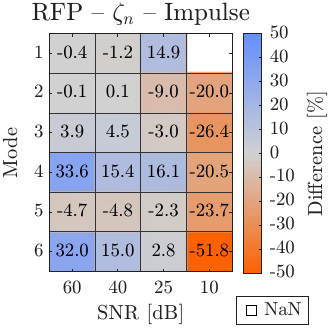}
        \subcaption{}\label{fig:fig8d}
    \end{minipage}\hfill
    \begin{minipage}[t]{0.32\textwidth}
        \centering
        \includegraphics[width=\linewidth]{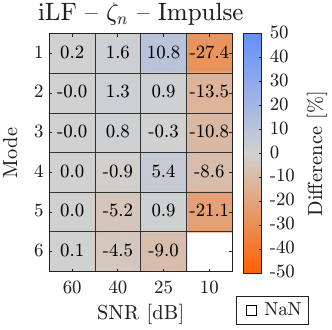}
        \subcaption{}\label{fig:fig8e}
    \end{minipage}\hfill
    \begin{minipage}[t]{0.32\textwidth}
        \centering
        \includegraphics[width=\linewidth]{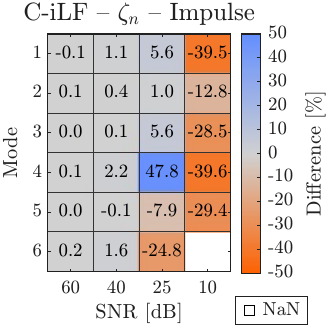}
        \subcaption{}\label{fig:fig8f}
    \end{minipage}
    \caption{Impulse excitation: signed relative $\zeta_n$ deviation of each tracked mode {from its analytical value}, in per cent, per SNR level, for (a) N4SID, (b) DMD, (c) pLSCF, (d) RFP, (e) standard iLF, (f) \protect{C-iLF}; {white cells mark modes no longer recovered}.}
    \label{fig:fig8}
\end{figure*}

\begin{figure*}[!htbp]
    \centering
    \begin{minipage}[t]{0.32\textwidth}
        \centering
        \includegraphics[width=\linewidth]{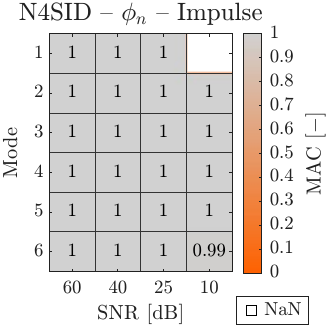}
        \subcaption{}\label{fig:fig9a}
    \end{minipage}\hfill
    \begin{minipage}[t]{0.32\textwidth}
        \centering
        \includegraphics[width=\linewidth]{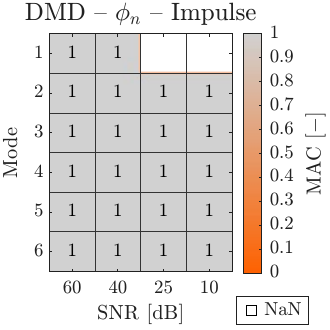}
        \subcaption{}\label{fig:fig9b}
    \end{minipage}\hfill
    \begin{minipage}[t]{0.32\textwidth}
        \centering
        \includegraphics[width=\linewidth]{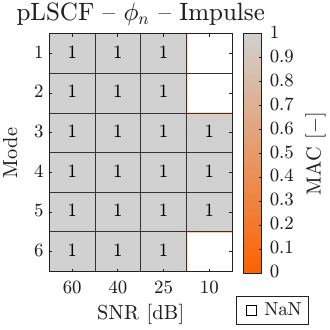}
        \subcaption{}\label{fig:fig9c}
    \end{minipage}\\[6pt]
    \begin{minipage}[t]{0.32\textwidth}
        \centering
        \includegraphics[width=\linewidth]{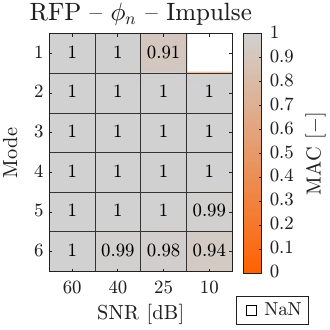}
        \subcaption{}\label{fig:fig9d}
    \end{minipage}\hfill
    \begin{minipage}[t]{0.32\textwidth}
        \centering
        \includegraphics[width=\linewidth]{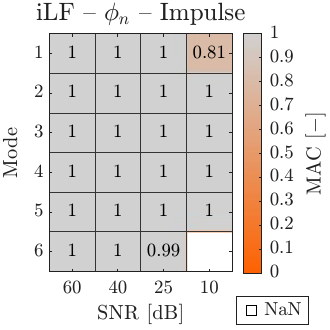}
        \subcaption{}\label{fig:fig9e}
    \end{minipage}\hfill
    \begin{minipage}[t]{0.32\textwidth}
        \centering
        \includegraphics[width=\linewidth]{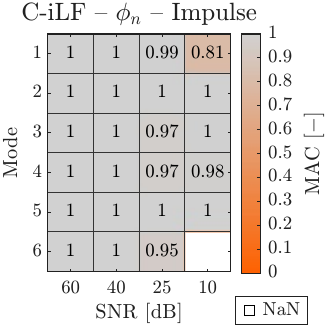}
        \subcaption{}\label{fig:fig9f}
    \end{minipage}
    \caption{Impulse excitation: MAC of each tracked mode {against the analytical \protect{$\bm{\phi}_n$}}, per SNR level, for (a) N4SID, (b) DMD, (c) pLSCF, (d) RFP, (e) standard iLF, (f) \protect{C-iLF}; {white cells mark modes no longer recovered}.}
    \label{fig:fig9}
\end{figure*}

\begin{figure*}[!htbp]
    \centering
    \begin{minipage}[t]{0.32\textwidth}
        \centering
        \includegraphics[width=\linewidth]{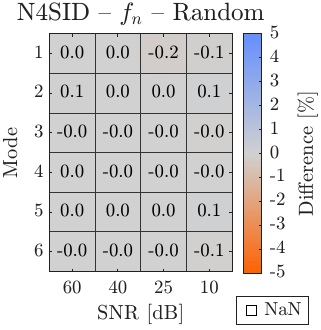}
        \subcaption{}\label{fig:fig10a}
    \end{minipage}\hfill
    \begin{minipage}[t]{0.32\textwidth}
        \centering
        \includegraphics[width=\linewidth]{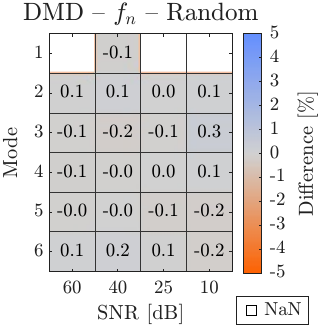}
        \subcaption{}\label{fig:fig10b}
    \end{minipage}\hfill
    \begin{minipage}[t]{0.32\textwidth}
        \centering
        \includegraphics[width=\linewidth]{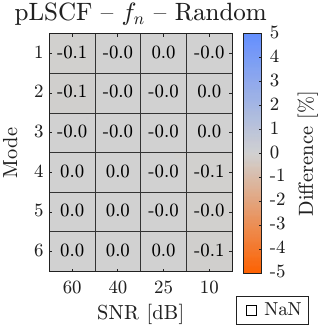}
        \subcaption{}\label{fig:fig10c}
    \end{minipage}\\[6pt]
    \begin{minipage}[t]{0.32\textwidth}
        \centering
        \includegraphics[width=\linewidth]{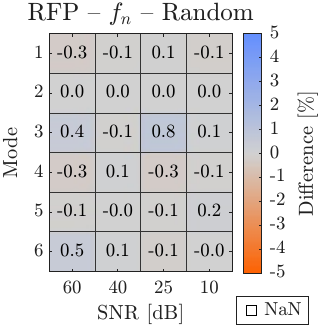}
        \subcaption{}\label{fig:fig10d}
    \end{minipage}\hfill
    \begin{minipage}[t]{0.32\textwidth}
        \centering
        \includegraphics[width=\linewidth]{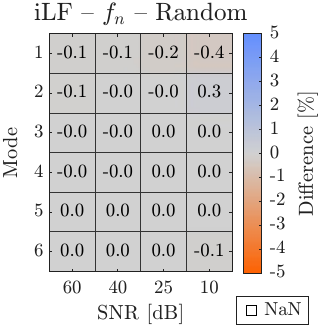}
        \subcaption{}\label{fig:fig10e}
    \end{minipage}\hfill
    \begin{minipage}[t]{0.32\textwidth}
        \centering
        \includegraphics[width=\linewidth]{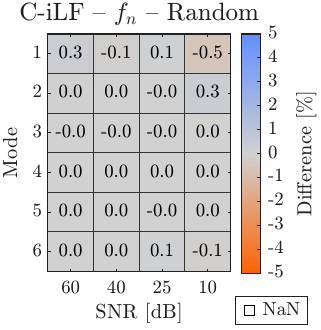}
        \subcaption{}\label{fig:fig10f}
    \end{minipage}
    \caption{Random excitation: signed relative $f_n$ deviation of each tracked mode {from its analytical value}, in per cent, per SNR level, for (a) N4SID, (b) DMD, (c) pLSCF, (d) RFP, (e) standard iLF, (f) C-iLF; {white cells mark modes no longer recovered}.}
    \label{fig:fig10}
\end{figure*}

\begin{figure*}[!htbp]
    \centering
    \begin{minipage}[t]{0.32\textwidth}
        \centering
        \includegraphics[width=\linewidth]{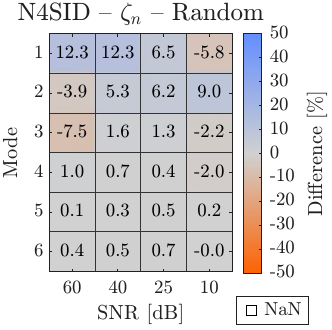}
        \subcaption{}\label{fig:fig11a}
    \end{minipage}\hfill
    \begin{minipage}[t]{0.32\textwidth}
        \centering
        \includegraphics[width=\linewidth]{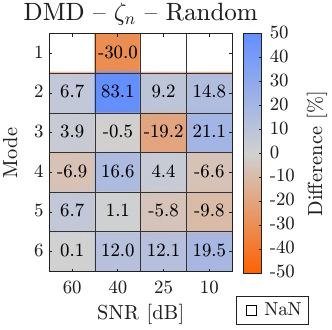}
        \subcaption{}\label{fig:fig11b}
    \end{minipage}\hfill
    \begin{minipage}[t]{0.32\textwidth}
        \centering
        \includegraphics[width=\linewidth]{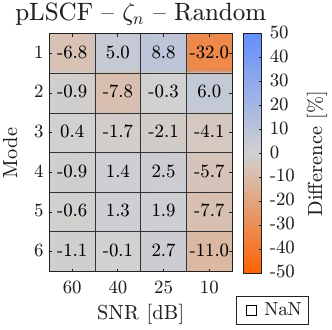}
        \subcaption{}\label{fig:fig11c}
    \end{minipage}\\[6pt]
    \begin{minipage}[t]{0.32\textwidth}
        \centering
        \includegraphics[width=\linewidth]{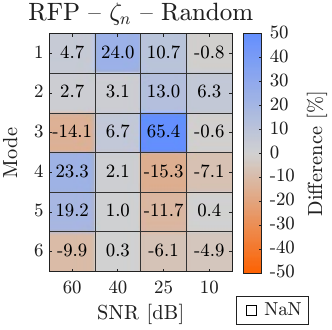}
        \subcaption{}\label{fig:fig11d}
    \end{minipage}\hfill
    \begin{minipage}[t]{0.32\textwidth}
        \centering
        \includegraphics[width=\linewidth]{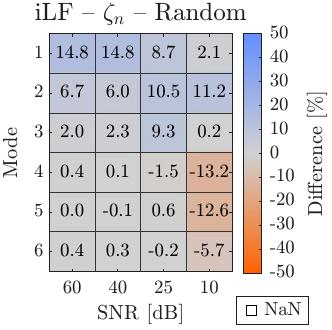}
        \subcaption{}\label{fig:fig11e}
    \end{minipage}\hfill
    \begin{minipage}[t]{0.32\textwidth}
        \centering
        \includegraphics[width=\linewidth]{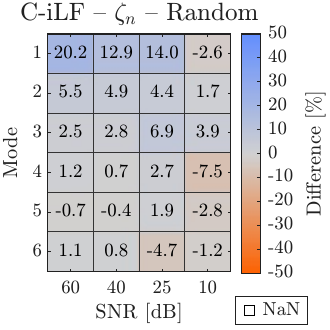}
        \subcaption{}\label{fig:fig11f}
    \end{minipage}
    \caption{Random excitation: signed relative $\zeta_n$ deviation of each tracked mode {from its analytical value}, in per cent, per SNR level, for (a) N4SID, (b) DMD, (c) pLSCF, (d) RFP, (e) standard iLF, (f) \protect{C-iLF}; {white cells mark modes no longer recovered}.}
    \label{fig:fig11}
\end{figure*}

\begin{figure*}[!htbp]
    \centering
    \begin{minipage}[t]{0.32\textwidth}
        \centering
        \includegraphics[width=\linewidth]{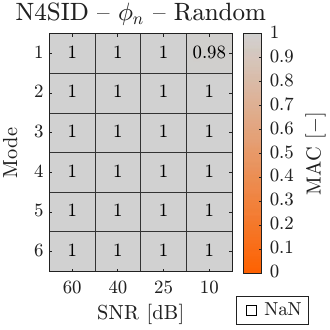}
        \subcaption{}\label{fig:fig12a}
    \end{minipage}\hfill
    \begin{minipage}[t]{0.32\textwidth}
        \centering
        \includegraphics[width=\linewidth]{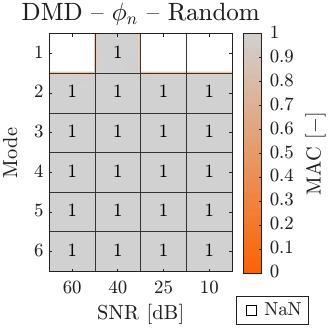}
        \subcaption{}\label{fig:fig12b}
    \end{minipage}\hfill
    \begin{minipage}[t]{0.32\textwidth}
        \centering
        \includegraphics[width=\linewidth]{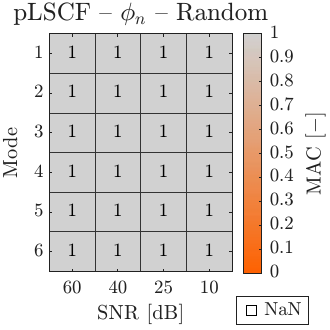}
        \subcaption{}\label{fig:fig12c}
    \end{minipage}\\[6pt]
    \begin{minipage}[t]{0.32\textwidth}
        \centering
        \includegraphics[width=\linewidth]{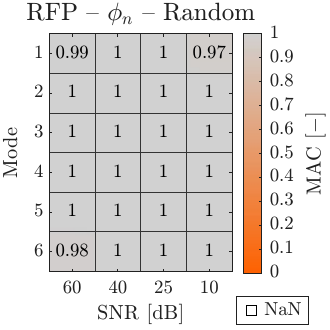}
        \subcaption{}\label{fig:fig12d}
    \end{minipage}\hfill
    \begin{minipage}[t]{0.32\textwidth}
        \centering
        \includegraphics[width=\linewidth]{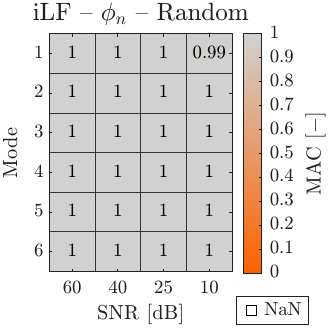}
        \subcaption{}\label{fig:fig12e}
    \end{minipage}\hfill
    \begin{minipage}[t]{0.32\textwidth}
        \centering
        \includegraphics[width=\linewidth]{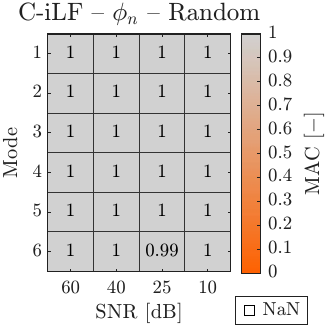}
        \subcaption{}\label{fig:fig12f}
    \end{minipage}
    \caption{Random excitation: MAC of each tracked mode {against the analytical \protect{$\bm{\phi}_n$}}, per SNR level, for (a) N4SID, (b) DMD, (c) pLSCF, (d) RFP, (e) standard iLF, (f) \protect{C-iLF}; {white cells mark modes no longer recovered}.}
    \label{fig:fig12}
\end{figure*}

\begin{figure*}[!htbp]
    \centering
    \begin{minipage}[t]{0.32\textwidth}
        \centering
        \includegraphics[width=\linewidth]{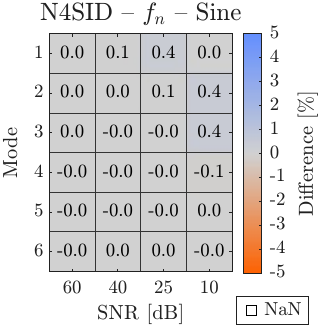}
        \subcaption{}\label{fig:fig13a}
    \end{minipage}\hfill
    \begin{minipage}[t]{0.32\textwidth}
        \centering
        \includegraphics[width=\linewidth]{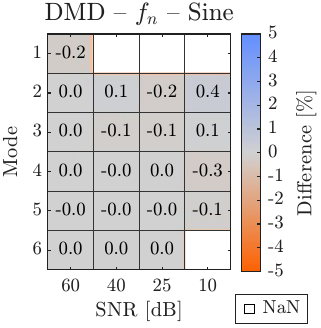}
        \subcaption{}\label{fig:fig13b}
    \end{minipage}\hfill
    \begin{minipage}[t]{0.32\textwidth}
        \centering
        \includegraphics[width=\linewidth]{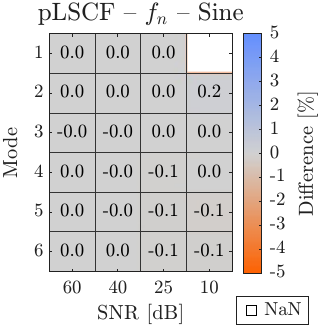}
        \subcaption{}\label{fig:fig13c}
    \end{minipage}\\[6pt]
    \begin{minipage}[t]{0.32\textwidth}
        \centering
        \includegraphics[width=\linewidth]{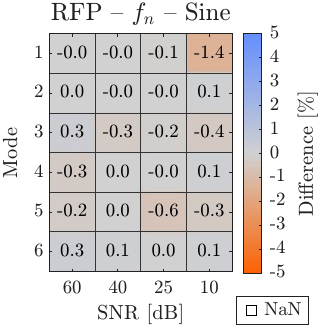}
        \subcaption{}\label{fig:fig13d}
    \end{minipage}\hfill
    \begin{minipage}[t]{0.32\textwidth}
        \centering
        \includegraphics[width=\linewidth]{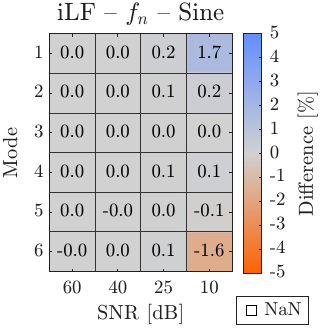}
        \subcaption{}\label{fig:fig13e}
    \end{minipage}\hfill
    \begin{minipage}[t]{0.32\textwidth}
        \centering
        \includegraphics[width=\linewidth]{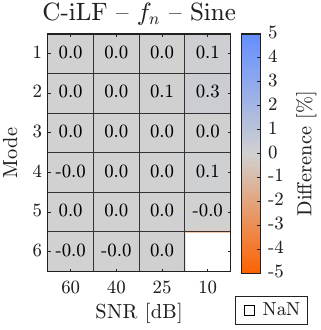}
        \subcaption{}\label{fig:fig13f}
    \end{minipage}
    \caption{Swept-sine excitation: signed relative \protect{$f_n$} deviation of each tracked mode {from its analytical value}, in per cent, per SNR level, for (a) N4SID, (b) DMD, (c) pLSCF, (d) RFP, (e) standard iLF, (f) \protect{C-iLF}; {white cells mark modes no longer recovered}.}
    \label{fig:fig13}
\end{figure*}

\begin{figure*}[!htbp]
    \centering
    \begin{minipage}[t]{0.32\textwidth}
        \centering
        \includegraphics[width=\linewidth]{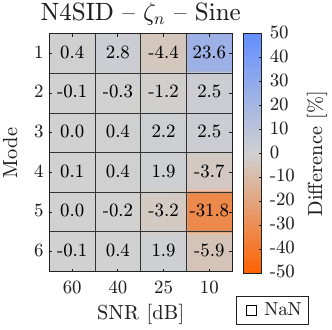}
        \subcaption{}\label{fig:fig14a}
    \end{minipage}\hfill
    \begin{minipage}[t]{0.32\textwidth}
        \centering
        \includegraphics[width=\linewidth]{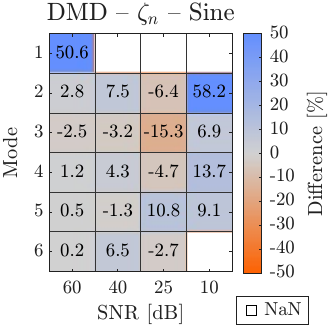}
        \subcaption{}\label{fig:fig14b}
    \end{minipage}\hfill
    \begin{minipage}[t]{0.32\textwidth}
        \centering
        \includegraphics[width=\linewidth]{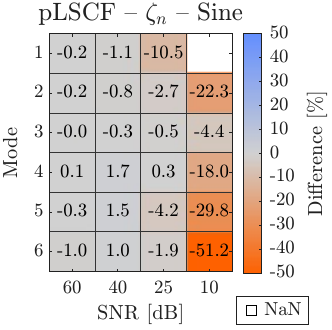}
        \subcaption{}\label{fig:fig14c}
    \end{minipage}\\[6pt]
    \begin{minipage}[t]{0.32\textwidth}
        \centering
        \includegraphics[width=\linewidth]{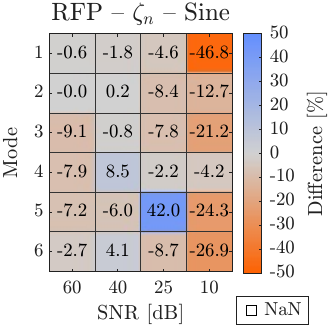}
        \subcaption{}\label{fig:fig14d}
    \end{minipage}\hfill
    \begin{minipage}[t]{0.32\textwidth}
        \centering
        \includegraphics[width=\linewidth]{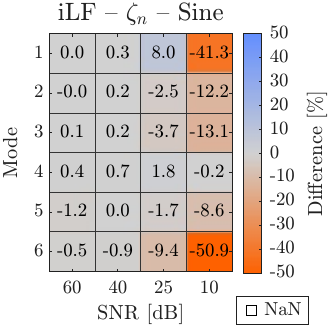}
        \subcaption{}\label{fig:fig14e}
    \end{minipage}\hfill
    \begin{minipage}[t]{0.32\textwidth}
        \centering
        \includegraphics[width=\linewidth]{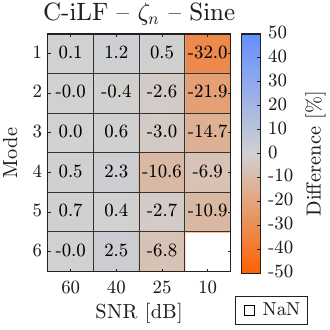}
        \subcaption{}\label{fig:fig14f}
    \end{minipage}
    \caption{Swept-sine excitation: signed relative \protect{$\zeta_n$} deviation of each tracked mode {from its analytical value}, in per cent, per SNR level, for (a) N4SID, (b) DMD, (c) pLSCF, (d) RFP, (e) standard iLF, (f) \protect{C-iLF}; {white cells mark modes no longer recovered}.}
    \label{fig:fig14}
\end{figure*}

\begin{figure*}[!htbp]
    \centering
    \begin{minipage}[t]{0.32\textwidth}
        \centering
        \includegraphics[width=\linewidth]{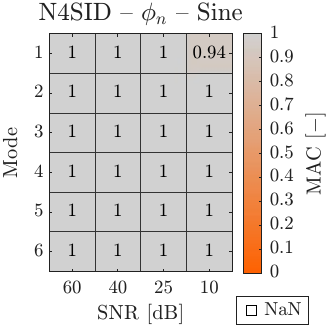}
        \subcaption{}\label{fig:fig15a}
    \end{minipage}\hfill
    \begin{minipage}[t]{0.32\textwidth}
        \centering
        \includegraphics[width=\linewidth]{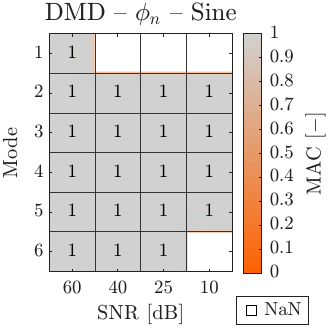}
        \subcaption{}\label{fig:fig15b}
    \end{minipage}\hfill
    \begin{minipage}[t]{0.32\textwidth}
        \centering
        \includegraphics[width=\linewidth]{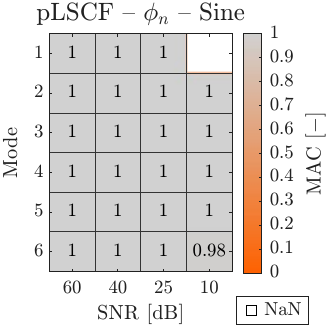}
        \subcaption{}\label{fig:fig15c}
    \end{minipage}\\[6pt]
    \begin{minipage}[t]{0.32\textwidth}
        \centering
        \includegraphics[width=\linewidth]{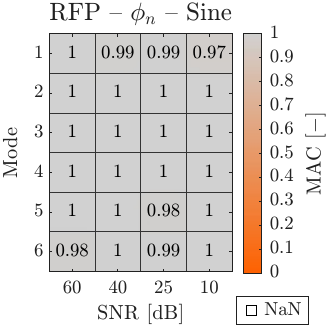}
        \subcaption{}\label{fig:fig15d}
    \end{minipage}\hfill
    \begin{minipage}[t]{0.32\textwidth}
        \centering
        \includegraphics[width=\linewidth]{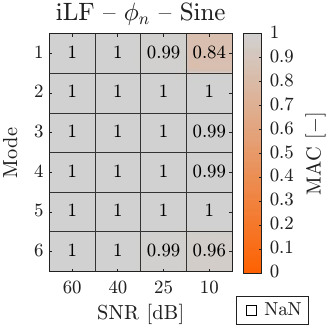}
        \subcaption{}\label{fig:fig15e}
    \end{minipage}\hfill
    \begin{minipage}[t]{0.32\textwidth}
        \centering
        \includegraphics[width=\linewidth]{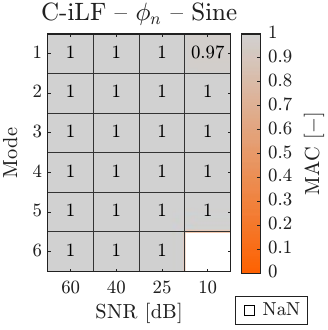}
        \subcaption{}\label{fig:fig15f}
    \end{minipage}
    \caption{Swept-sine excitation: MAC of each tracked mode {against the analytical \protect{$\bm{\phi}_n$}}, per SNR level, for (a) N4SID, (b) DMD, (c) pLSCF, (d) RFP, (e) standard iLF, (f) \protect{C-iLF}; {white cells mark modes no longer recovered}.}
    \label{fig:fig15}
\end{figure*}

\begin{figure*}[!htbp]
    \centering
    \begin{minipage}[t]{0.32\textwidth}
        \centering
        \includegraphics[width=\linewidth]{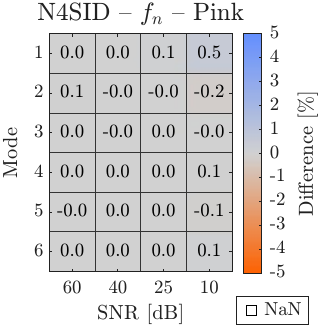}
        \subcaption{}\label{fig:fig16a}
    \end{minipage}\hfill
    \begin{minipage}[t]{0.32\textwidth}
        \centering
        \includegraphics[width=\linewidth]{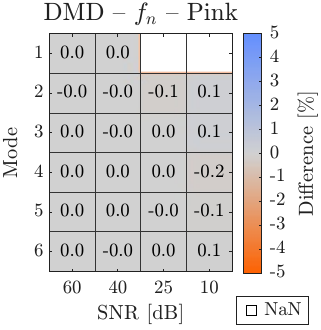}
        \subcaption{}\label{fig:fig16b}
    \end{minipage}\hfill
    \begin{minipage}[t]{0.32\textwidth}
        \centering
        \includegraphics[width=\linewidth]{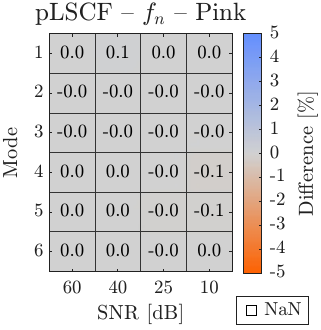}
        \subcaption{}\label{fig:fig16c}
    \end{minipage}\\[6pt]
    \begin{minipage}[t]{0.32\textwidth}
        \centering
        \includegraphics[width=\linewidth]{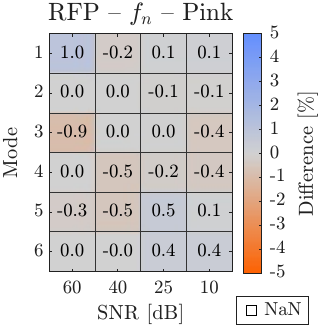}
        \subcaption{}\label{fig:fig16d}
    \end{minipage}\hfill
    \begin{minipage}[t]{0.32\textwidth}
        \centering
        \includegraphics[width=\linewidth]{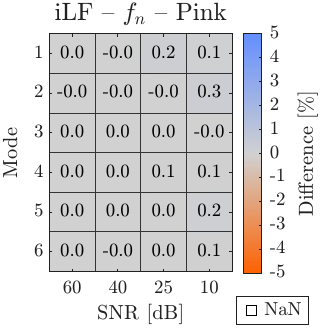}
        \subcaption{}\label{fig:fig16e}
    \end{minipage}\hfill
    \begin{minipage}[t]{0.32\textwidth}
        \centering
        \includegraphics[width=\linewidth]{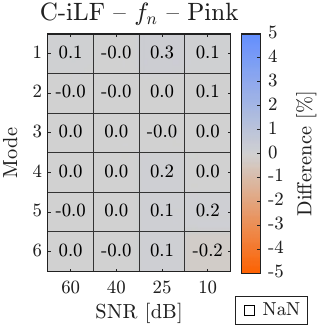}
        \subcaption{}\label{fig:fig16f}
    \end{minipage}
    \caption{Pink-noise excitation: signed relative \protect{$f_n$} deviation of each tracked mode {from its analytical value}, in per cent, per SNR level, for (a) N4SID, (b) DMD, (c) pLSCF, (d) RFP, (e) standard iLF, (f) \protect{C-iLF}; {white cells mark modes no longer recovered}.}
    \label{fig:fig16}
\end{figure*}

\begin{figure*}[!htbp]
    \centering
    \begin{minipage}[t]{0.32\textwidth}
        \centering
        \includegraphics[width=\linewidth]{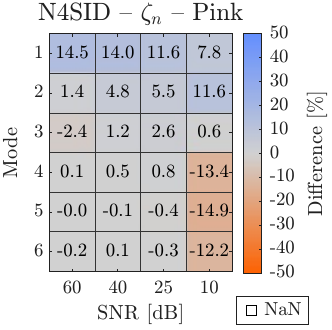}
        \subcaption{}\label{fig:fig17a}
    \end{minipage}\hfill
    \begin{minipage}[t]{0.32\textwidth}
        \centering
        \includegraphics[width=\linewidth]{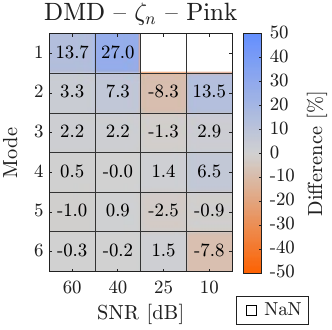}
        \subcaption{}\label{fig:fig17b}
    \end{minipage}\hfill
    \begin{minipage}[t]{0.32\textwidth}
        \centering
        \includegraphics[width=\linewidth]{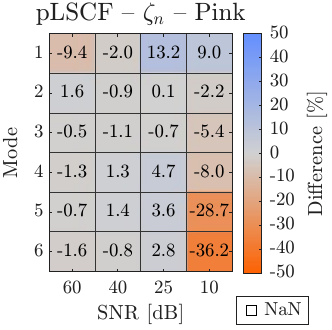}
        \subcaption{}\label{fig:fig17c}
    \end{minipage}\\[6pt]
    \begin{minipage}[t]{0.32\textwidth}
        \centering
        \includegraphics[width=\linewidth]{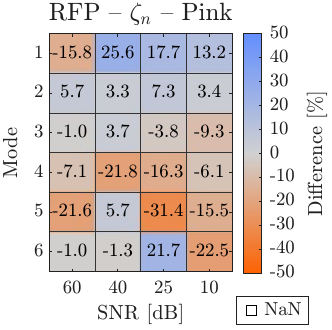}
        \subcaption{}\label{fig:fig17d}
    \end{minipage}\hfill
    \begin{minipage}[t]{0.32\textwidth}
        \centering
        \includegraphics[width=\linewidth]{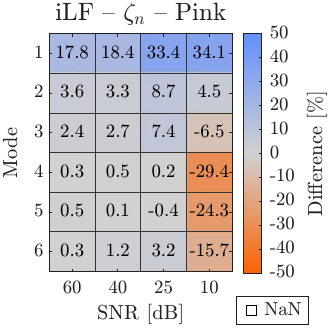}
        \subcaption{}\label{fig:fig17e}
    \end{minipage}\hfill
    \begin{minipage}[t]{0.32\textwidth}
        \centering
        \includegraphics[width=\linewidth]{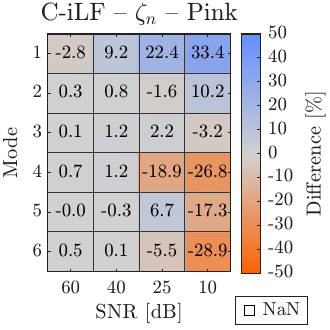}
        \subcaption{}\label{fig:fig17f}
    \end{minipage}
    \caption{Pink-noise excitation: signed relative \protect{$\zeta_n$} deviation of each tracked mode {from its analytical value}, in per cent, per SNR level, for (a) N4SID, (b) DMD, (c) pLSCF, (d) RFP, (e) standard iLF, (f) \protect{C-iLF}; {white cells mark modes no longer recovered}.}
    \label{fig:fig17}
\end{figure*}

\begin{figure*}[!htbp]
    \centering
    \begin{minipage}[t]{0.32\textwidth}
        \centering
        \includegraphics[width=\linewidth]{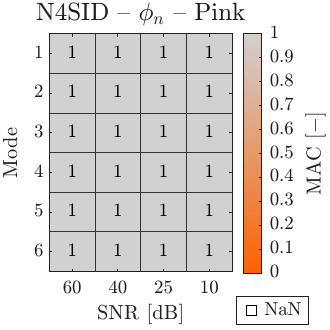}
        \subcaption{}\label{fig:fig18a}
    \end{minipage}\hfill
    \begin{minipage}[t]{0.32\textwidth}
        \centering
        \includegraphics[width=\linewidth]{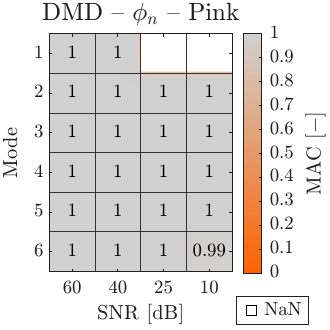}
        \subcaption{}\label{fig:fig18b}
    \end{minipage}\hfill
    \begin{minipage}[t]{0.32\textwidth}
        \centering
        \includegraphics[width=\linewidth]{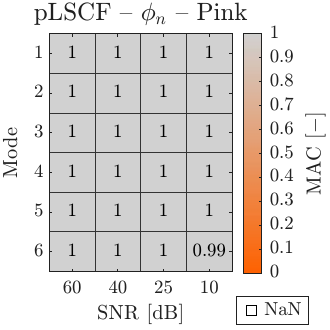}
        \subcaption{}\label{fig:fig18c}
    \end{minipage}\\[6pt]
    \begin{minipage}[t]{0.32\textwidth}
        \centering
        \includegraphics[width=\linewidth]{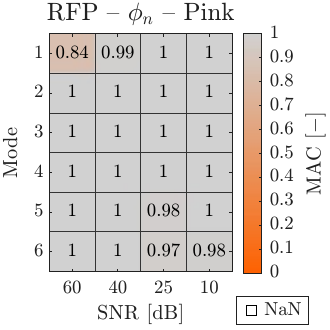}
        \subcaption{}\label{fig:fig18d}
    \end{minipage}\hfill
    \begin{minipage}[t]{0.32\textwidth}
        \centering
        \includegraphics[width=\linewidth]{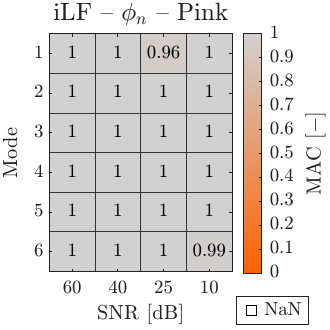}
        \subcaption{}\label{fig:fig18e}
    \end{minipage}\hfill
    \begin{minipage}[t]{0.32\textwidth}
        \centering
        \includegraphics[width=\linewidth]{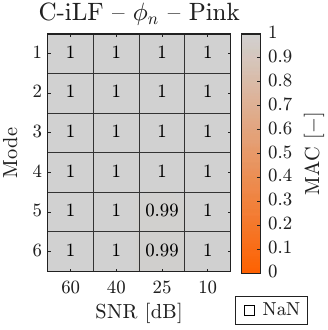}
        \subcaption{}\label{fig:fig18f}
    \end{minipage}
    \caption{Pink-noise excitation: MAC of each tracked mode {against the analytical \protect{$\bm{\phi}_n$}}, per SNR level, for (a) N4SID, (b) DMD, (c) pLSCF, (d) RFP, (e) standard iLF, (f) \protect{C-iLF}; {white cells mark modes no longer recovered}.}
    \label{fig:fig18}
\end{figure*}

{As for the noise-free cases, every noisy result is compared with the analytical truth of \cref{tab:num_baseline}. The stable poles of each method are searched, from the highest model order downward, for the analytical mode. 
Unlike the previous manual selection for the noise-free comparisons, this search uses the analytical natural frequencies and mode shapes to select the reported poles.
A mode counts as recovered when a stable pole lies within 5\% of its analytical frequency with a MAC of at least 0.8 against the analytical shape. 
The maps report deviations from the analytical reference at each SNR, that is, the noise-free error of \cref{sec:preexc,sec:num_other_inputs} together with the degradation caused by the noise.} 
The results are presented as per-method maps whose rows are the modes and whose columns the four SNR levels, with the numerical value printed in each cell. {The colour convention is common to the three quantities, and grey always marks the absence of error. Relative deviations of $f_n$ and $\zeta_n$ use a diverging scale from orange (negative) through grey (zero) to blue (positive), MAC values use the orange (0) to grey (1) half of the same scale, and a white cell marks a mode no longer recovered.} Each input is documented by three such figures, one per quantity, {$f_n$}, $\zeta_n$, and $\bm{\phi}_n$ (MAC): \cref{fig:fig7,fig:fig8,fig:fig9} for the impulse, \cref{fig:fig10,fig:fig11,fig:fig12} for the random input, \cref{fig:fig13,fig:fig14,fig:fig15} for the swept sine, and \cref{fig:fig16,fig:fig17,fig:fig18} for pink noise. The twelve figures share the same six-panel layout, with the methods in the order N4SID, DMD, pLSCF, RFP, standard iLF, and C-iLF. The impulse input (\cref{fig:fig7}) opens the sequence.

Because the impulse FRF is computed by {pointwise} division of the output and input spectra, additive noise reaches the estimators unaveraged, and the frequency maps of \cref{fig:fig7} show its first effect in the pattern of lost modes rather than in the values of the surviving ones. Down to 25 dB every recovered frequency lies within 1.5\% of its {analytical} value, the largest excursion being the -1.42\% of the {C-iLF} on mode 4, and the only exception at 10 dB is the standard iLF on the {first mode} (-4.91\%). The white cells concentrate at the harshest level: N4SID and the RFP each lose the first mode, pLSCF loses modes 1, 2, and 6, the standard iLF {and the C-iLF lose mode 6,} whereas DMD, the only time-domain method, already loses the first mode from 25 dB, because the unaveraged noise floor of the IRF masks the smallest-amplitude decaying component first. 
The recovered frequencies satisfy the 5\% tracking window by construction,
and the damping results that follow carry the actual degradation. This is expected as $\zeta_n$ identification is recognised as being more volatile than $f_n$ and $\bm{\phi}_n$.

The pLSCF estimates of $\zeta_n$ degrade most gradually, holding its worst damping deviation to 1.9\% down to 40 dB and to 9.6\% at 25 dB, until it recovers only three modes at 10 dB. N4SID remains within 2.4\% to 40 dB before reaching deviations of 26.8\% at 25 dB and 46.0\% at 10 dB, where it also loses a mode, whereas the RFP shows a {33.6\%} damping excursion already at 60 dB, and DMD loses a mode from 25 dB onwards. The standard iLF stays below 5.2\% to 40 dB and then drifts to 10.8\% and 27.4\% on five recovered modes, {while the {C-iLF} stays below 2.3\% to 40 dB, reaches 47.8\% at 25 dB and drifts to 39.6\% on five recovered modes at {10 dB}.} {At 25 dB the excursions of the C-iLF are isolated, 47.8\% on mode 4 and {-24.8\%} on mode 6 with the other four modes within 7.9\%, whereas at 10 dB every recovered mode drifts, by {-12.8\%} on mode 2 and by {-28.5\% to -39.6\%} on modes 1, 3, 4 and 5. The isolated excursions at 25 dB are compatible with the stabilisation criteria classifying noise-perturbed poles as stable, and the drift at 10 dB with the unaveraged noise entering the interpolation data directly.} On single-record data, finally, the polynomial pLSCF is the most noise-tolerant estimator of damping, and both iLF variants sit in the middle of the field.

The MAC maps in \cref{fig:fig9} are the least affected of the three quantities. Every recovered $\bm{\phi}_n$ of every method retains a MAC of at least 0.99 down to 40 dB. {Only four cases fall below 0.95: the 0.91 of the RFP on the first mode shape ($\bm{\phi}_1$) at 25 dB, the 0.94 of the same method on mode 6 at 10 dB, and the 0.81 of both iLF variants on $\bm{\phi}_1$ at 10 dB, which agree with their frequency deviations of {-4.91\% and -1.09\%} in }\cref{fig:fig7}{. Down to 25 dB the C-iLF holds 0.95 or better on every recovered mode, including the two cells that carry its largest damping excursions in }\cref{fig:fig8}{, so the noise-perturbed poles selected there still carry the correct residue direction.} Hence, under impulse response data, $\bm{\phi}_n$ are the last quantity to degrade, $f_n$ the second, and $\zeta_n$ the first, for all six methods alike.

Under random excitation, the averaging of the $H_1$ estimator absorbs a large share of the injected noise before it reaches the estimators, and the frequency maps of \cref{fig:fig10} reflect it: five of the six methods retain all six modes at every SNR, and {no recovered frequency deviates by more than 0.75\% from its analytical value. The largest deviation belongs to RFP on mode 3 at 25 dB. The C-iLF stays within 0.29\% down to 25 dB and reaches {{-0.54\%}} on the first mode at 10 dB, N4SID within 0.18\% and the standard iLF within 0.38\% at every level. The first-mode deviation of the C-iLF is here smaller than the {-1.08\%} of the noise-free selection of} {\cref{fig:fig4a}.} DMD is the exception in coverage rather than in accuracy. It {loses $f_1$} at three of the four levels, the IRF-based realisation being unable to separate the component with the slowest exponential decay from the residual noise floor of the averaged FRF once that floor is transformed back into the time domain.

{Measured against the analytical truth, the damping maps in \cref{fig:fig11} are dominated by the first mode, whose leakage-affected peak biases the damping of every frequency-domain estimator already at 60 dB: by 20.2\% for the C-iLF, 14.8\% for the standard iLF, 12.3\% for N4SID, and 6.8\% for pLSCF. {For the C-iLF this bias falls to 12.9\% at 40 dB and 14.0\% at 25 dB and changes sign at 10 dB ({-2.6\%}). On modes 2 to 6, the C-iLF stays within 7.5\% at every SNR, and its median error over the six modes lies between 1.8\% and 4.5\% at every level.} The standard iLF follows the same pattern, with a median of 1.2\% at 60 dB and 8.4\% at 10 dB and a worst case on modes 2 to 6 of 13.2\% on mode 4 at 10 dB, whereas pLSCF is the most accurate method down to 25 dB, with medians of 0.9\% to 2.3\%, before reaching 32.0\% on the first mode at 10 dB. The RFP carries excursions of 23\% to 65\% at 60 to 25 dB, the largest on mode 3 at 25 dB, and DMD, besides losing the first mode, overestimates $\zeta_2$ by 83.1\% at 40 dB. Thus, on the input most representative of operational practice, the damping of the iLF pair degrades gradually with the noise, at a rate comparable to that of pLSCF, and its largest errors are those that the leakage of the first mode imposes on every frequency-domain estimator.}

The MAC maps of \cref{fig:fig12} confirm that the averaged ($H_1$) FRF preserves the residue directions almost intact: no recovered mode of any method falls below {0.97, and the only values below 0.99 belong to RFP (0.977 on mode 6 at 60 dB and 0.973 on mode 1 at 10 dB), {and} to N4SID and the standard iLF on the first mode at 10 dB (0.982 and 0.989). {The C-iLF holds 0.993 or better on every mode and SNR,} and all methods retain MAC values of 0.97 to 1 at 10 dB, so the $H_1$-estimated random input yields the most stable shapes of the four excitations.}

On the swept-sine input the frequency maps of \cref{fig:fig13} remain within 0.6\% for every recovered mode down to 25 dB, and the deviations above 1\% all occur at 10 dB: the standard iLF on $f_1$ (+1.70\%) and on $f_6$ (-1.61\%) and the RFP on {$f_1$} (-1.39\%). The pattern of lost modes is milder than under the impulse, because the swept sine delivers its energy over the whole record and the noise floor is correspondingly lower relative to the response. Only DMD loses $f_1$ by 40 dB and mode 6 by 10 dB, while pLSCF loses mode 1 and the C-iLF mode 6 at {10 dB} alone. N4SID, the RFP, and the standard iLF retain all six modes at every level.

In \cref{fig:fig14}, pLSCF and the two iLF variants remain below {2.7\%} in damping errors to 40 dB, and the paths then diverge at lower SNR. {At 25 dB the standard iLF holds 9.4\% where the complex-valued one reaches 10.6\%, on mode 4 alone, with the other five modes within 6.8\%, and at 10 dB, the standard variant degrades to 50.9\% while the complex-valued one returns 32.0\% on five recovered modes.} Likewise, pLSCF-identified $\zeta_n$ deteriorates at the harshest SNR level ({51.2\%}, five modes). {N4SID, whose curated noise-free selection understated $\zeta_2$ by 19.2\%, is tracked here on a pole that stays within 4.4\% of the analytical damping down to 25 dB, before reaching 31.8\% on mode 5 at 10 dB.} The RFP spans {8--47\%} with its largest error on mode 5 at 25 dB ({42.0\%}) and on the first mode at {10 dB (-46.8\%)}. {Conversely, DMD, before losing the first mode,} overestimates its damping by 50.6\% at 60 dB. The single-record character of the swept-sine FRF thus reproduces the impulse behaviour, with the two iLF variants{, N4SID,} and pLSCF forming the accurate group down to 40 dB and the whole field failing at 10 dB.

The swept-sine MAC maps in \cref{fig:fig15} depart from unity {on $\bm{\phi}_1$ almost exclusively}. {The C-iLF holds 0.996 or better down to 25 dB and drops to 0.97 at 10 dB, the standard iLF to 0.84 at 10 dB, together with 0.96 on mode 6 at that level.} {The MAC of N4SID is 0.94 at 10 dB and that of the RFP 0.97}; every other recovered value of every method stays at 0.98 or above. {The largest damping deviation of the C-iLF at 25 dB in }\cref{fig:fig14}{, {-10.6\%} on mode 4, comes with a MAC of 0.997, so the shape of that pole is intact and the damping alone flags it.}

Under pink noise the frequency maps of \cref{fig:fig16} {show} {errors comparable to those under random excitation}: every recovered mode of every method lies within {{1\%}} of its {analytical} value at every SNR, {and within 0.55\% outside the RFP at 60 dB, which reaches 0.98\% on mode 1 and -0.88\% on mode 3}. The two iLF variants stay within 0.3\% throughout. The $H_1$ averaging accounts for this stability, as under random excitation. {The missed identifications are confined to $f_1$ of DMD, lost at 25 and 10 dB. At every level the C-iLF recovers the first mode within 0.30\% in frequency and with a MAC of at least 0.995 against the analytical shape, whereas its curated noise-free selection in }\cref{fig:fig6c}{ carried a MAC of 0.48. Therefore, a stable pole with the correct mode shape exists on the pink-noise diagrams. The remaining five methods retain all six modes at every level.}

{The damping maps of \cref{fig:fig17} separate the first mode from the others, as under random excitation. {On modes 2 to 6, pLSCF and the C-iLF are the tightest of the field at 60 and 40 dB, within 1.6\% and 1.3\%, against 3.6\% for the standard iLF and 4.8\% for N4SID. On the first mode, by contrast, every other method carries a bias already at 60 dB: {-9.4\%} for pLSCF, 13.7\% for DMD, 14.5\% for N4SID, {-15.8\%} for the RFP and 17.8\% for the standard iLF, whereas the C-iLF lies at {-2.8\%} there and its bias grows to 9.2\%, 22.4\% and 33.4\% as the SNR falls. Below 40 dB the degradation moves to the upper modes: at 25 dB the C-iLF reaches {-18.9\%} on mode 4, and at 10 dB it reaches {-26.8\% and -28.9\%} on modes 4 and 6, the standard iLF} {-29.4\%} on mode 4 and 34.1\% on the first mode, pLSCF {-36.2\%} on mode 6, and N4SID {-14.9\%} on mode 5, while DMD loses the first mode from 25 dB, after a 27.0\% excursion on it at 40 dB, and otherwise stays within 13.5\%. The decaying (inversely proportional to frequency) pink noise spectrum leaves the upper modes with the least excitation, so the damping of modes 4 to 6 is the first to drift once the noise floor rises.}

{The MAC maps of \cref{fig:fig18} close the survey with the same stability observed under random excitation. Apart from the RFP on the first mode at 60 dB (0.836) and the standard iLF on the same mode at 25 dB (0.962), every recovered mode of every method retains a MAC of at least {0.97}, and the C-iLF holds {0.987 or better on every mode at every level, including modes 4 to 6 whose damping drifts in}} {\cref{fig:fig17}. Across the four inputs, then, the noise study sorts the methods by the processing of their data rather than by their algorithmic family: pLSCF degrades least in damping, the iLF pair and N4SID follow it closely on the deterministic inputs down to 40 dB, and on the $H_1$-estimated inputs the first mode carries a leakage-driven damping bias that every frequency-domain estimator shares. The shapes are in every case the last quantity to deteriorate, and no method retains its noise-free accuracy at 10 dB.}

Four conclusions emerge from the numerical campaign as a whole: 
\begin{enumerate}
    \item On noise-free data the {C-iLF} matches the accuracy of the established methods: it reproduces the baseline to numerical precision under impulse excitation, holds every damping error below {1\%} under swept-sine excitation, and, under random excitation, joins pLSCF and RFP as the only methods bounding the damping error by {5\%} on all six modes, {first mode} included, while returning {frequencies among the most accurate} of the field on modes 2 to 6.
    \item This accuracy comes at low computational cost: the full identification sweep completes in {1.1--1.5~s}, no slower than the standard iLF on three of the four inputs (because the real congruence transformation of \cref{sec:lf_partition} is omitted), and bettered only by pLSCF for the impulse excitation. 
    \item Under additive noise, its ranking follows the processing of the data: {on the $H_1$-estimated broadband inputs, the closest to operational practice, {the C-iLF recovers every mode at every SNR, with frequencies within 0.6\% and MAC values of at least 0.98 against the truth, and with damping errors on modes 2 to 6 comparable to those of pLSCF, the most accurate method in damping.}} On single-record inputs, conversely, the unaveraged noise enters the interpolation data directly{: down to 40 dB the C-iLF stays within 2.5\% in damping, at 25 dB it shows isolated excursions, and at 10 dB the whole field drifts.}
    \item {Its weaknesses are localised to the first mode of the two $H_1$-estimated inputs: the {-1.08\%} bias on $f_1$ under random excitation, the shape-inconsistent first mode under pink noise (MAC {0.48}) of the curated noise-free selections, and the damping bias that the first mode carries under noise. The last is shared by every frequency-domain method, and the noise study shows that a stable pole of the correct mode shape exists on the pink-noise diagrams {at every noise level}, so the C-iLF misfit lies in the pole retained by the curation rather than in the interpolant. In every case, the MAC flags the mode affected by mode shape inconsistencies.}
\end{enumerate}
The numerical benchmark therefore establishes that the complex-valued partition trades no accuracy against the real one wherever the FRF resolves the modes, and that its failure mode is detectable from the identification output itself. The next section confronts these findings with experimental data, on which neither the modal parameters nor the noise level are known a priori.

\section{Experimental case study}
\label{sec:exp_system}

\begin{figure}[!htbp]
    \centering

    \begin{subfigure}{\linewidth}
        \centering
        \resizebox{\linewidth}{!}{%
        \begin{tikzpicture}[
            >=Stealth,
            font=\small,
            spring/.style={thick, decorate,
                decoration={zigzag, segment length=5.5pt, amplitude=2.2pt,
                            pre length=4pt, post length=4pt}},
        ]
        \def\nmass{8}
        \def\massW{0.5}
        \def\massH{1.6}
        \def\gapW{1.3}
        \pgfmathsetmacro{\rodY}{0.5*\massH}
        \pgfmathsetmacro{\sprY}{0.3*\massH}

        \draw[thick, fill=black!15]
            (-0.9,{\rodY-0.08})
            rectangle
            ({\nmass*\massW+(\nmass-1)*\gapW+0.9},{\rodY+0.08});

        \draw[fill=black!50]
            (-0.26,{\rodY-0.18}) rectangle (0,{\rodY+0.18});
        \draw[->, thick]
            (-1.2,\rodY) node[left] {$F_{0}(t)$}
            -- (-0.26,\rodY);

        \xdef\xcursor{0}
        \foreach \i in {1,...,\nmass} {
            \pgfmathsetmacro{\xleft}{\xcursor}
            \pgfmathsetmacro{\xright}{\xleft+\massW}
            \pgfmathsetmacro{\xcenter}{\xleft+\massW/2}

            \draw[thick, fill=black!5]
                (\xleft,0) rectangle (\xright,\massH);
            \node[below] at (\xcenter,-0.05) {$m_{\i}$};

            \draw[fill=black!60]
                ({\xcenter-0.1},\massH)
                rectangle
                ({\xcenter+0.1},{\massH+0.18});
            \node[above] at (\xcenter,{\massH+0.2})
                {$\ddot{q}_{\i}(t)$};

            \ifnum\i<\nmass\relax
                \pgfmathsetmacro{\xnext}{\xright+\gapW}
                \draw[spring]
                    (\xright,\sprY) -- (\xnext,\sprY);
                \node[below]
                    at ({(\xright+\xnext)/2},{\sprY-0.12})
                    {$k_{\i}$};
                \xdef\xcursor{\xnext}
            \fi
        }
        \end{tikzpicture}%
        }
        \caption{}
        \label{fig:exp_rig_scheme}
    \end{subfigure}

    \par\medskip

    \begin{subfigure}{\linewidth}
        \centering
        \includegraphics[width=0.35\linewidth]{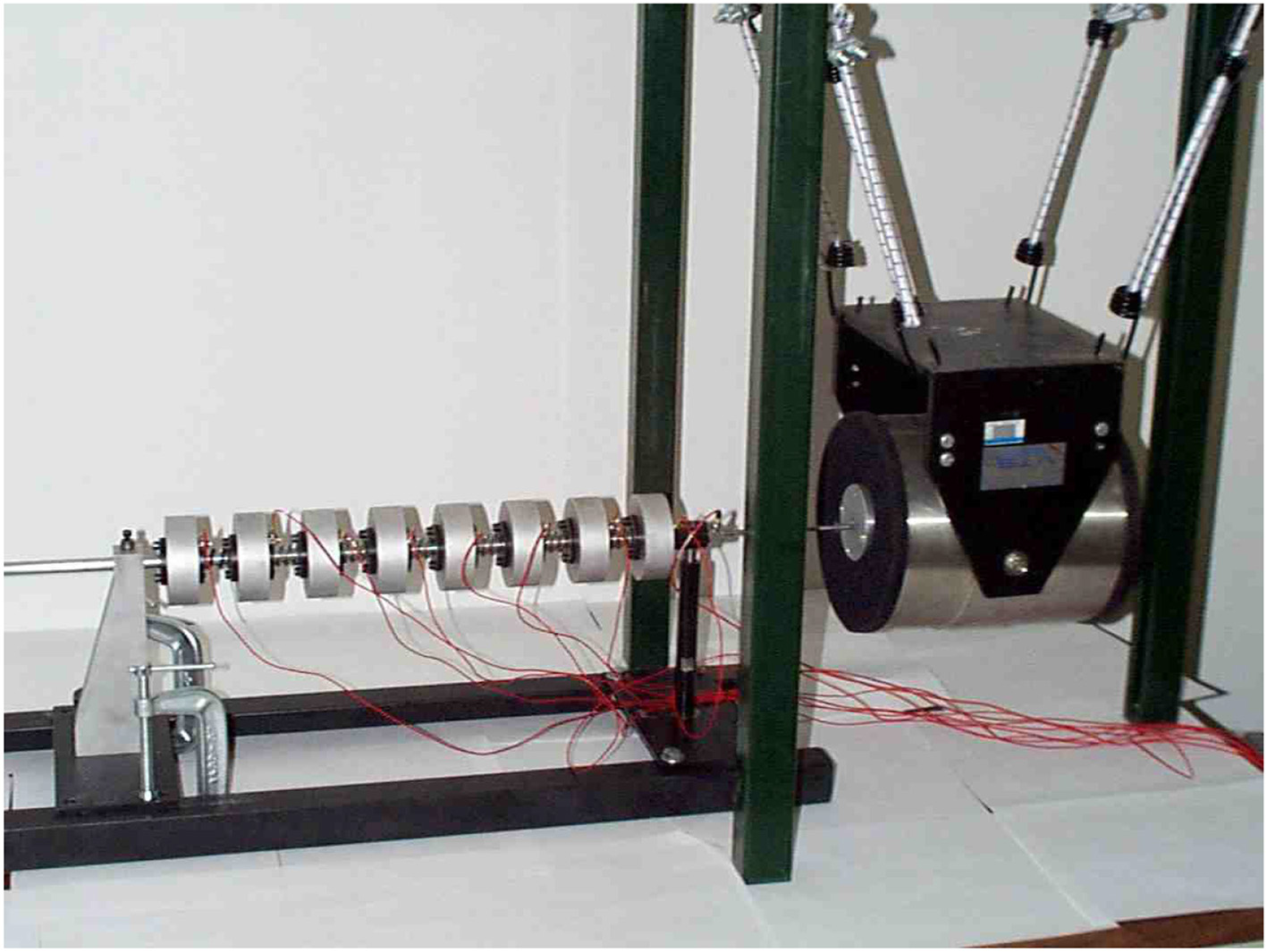}
        \caption{}
        \label{fig:exp_rig_photo}
    \end{subfigure}

    \caption{LANL \protect{8-DoF} system:
    (a) conceptual scheme; eight translating masses on a polished rod,
    connected by seven identical springs, excited at mass 1 by an impact
    hammer or an electrodynamic shaker through a force transducer;
    the acceleration of every mass is measured.
    (b) Photograph of the testbed, retrieved from \cite{Hemez2001}.}
    \label{fig:exp_rig}
\end{figure}
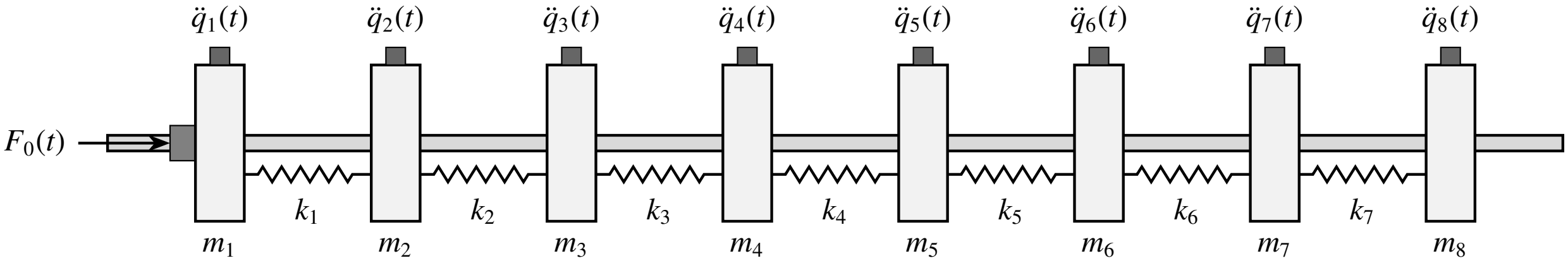
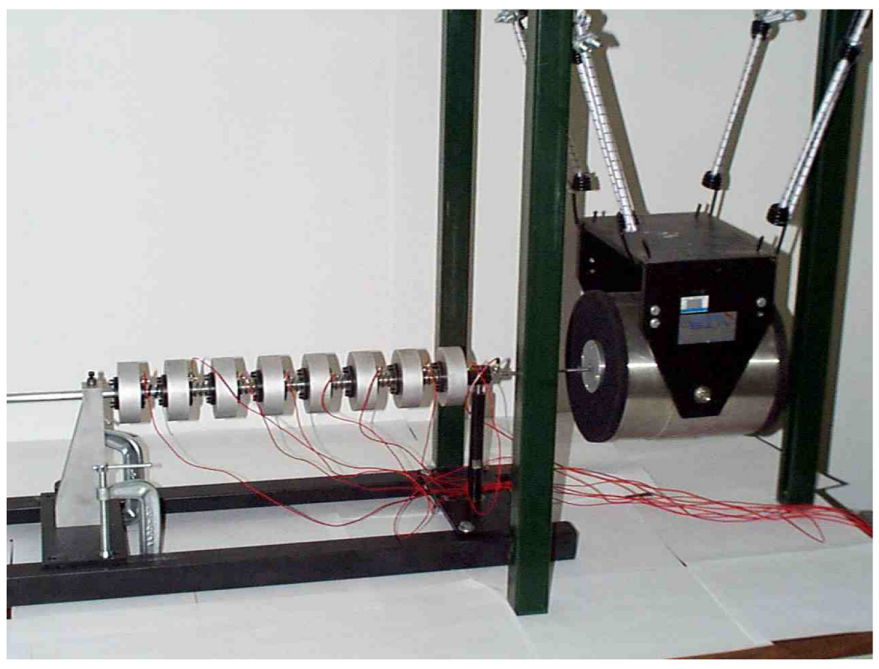

The numerical benchmark of \cref{sec:num_system} provides a controlled comparison against known analytical modal parameters.
In the experimental data, the damping is not proportional, and the input enters through a transducer whose mass and stiffness are part of the structure. The C-iLF is therefore now applied, together with the same five methods, to a laboratory benchmark for which independent identifications are available in the literature: the {8-DoF} mass--spring system of {LANL} \cite{Hemez2001}. This experimental testbed, sketched and shown in \cref{fig:exp_rig}, consists of eight aluminium discs, {25.4~mm} thick and {76.2~mm} in diameter, sliding on a polished steel rod through Teflon bushings and connected in series by seven identical coil springs. The nominal parameters are listed in \cref{tab:exp_nominal}: mass~1, which carries the shaker attachment hardware, weighs {559.3~g}, masses 2 to 8 weigh {419.4~g} each, and every spring has a constant linear stiffness of {56.7~kN~m\textsuperscript{-1}} in the configuration considered here. Damping is not designed into the system and arises from Coulomb friction between the bushings and the rod, a circumstance that deliberately places the benchmark outside the proportional-damping assumption of the numerical case. As Coulomb friction is amplitude-dependent, the identified modal parameters are effective linear descriptions of the particular excitation and response levels.

The authors of \cite{Hemez2001} report five identified $f_n$ and $\zeta_n$ in the {range} 20--100 Hz, but no mode shape data. 
In accordance with that work, these values are used here for comparison, restricting the analysis to the five reported elastic modes. The two remaining elastic modes of the nominal free--free chain, not addressed in \cite{Hemez2001}, are outside the scope of this comparison.

For the random record, the reference is the identification at the same drive level of 6~V without contact, read from the level-dependence plots of that work\footnote{Please note that these reference values are retrieved via graphical interpolation from \cite{Hemez2001}.}. The reference values used for the impulse record are listed as \textit{identified values} in Table 1 of \cite{Hemez2001}. The reference values are listed with the identified values in {\cref{tab:exp_imp,tab:exp_rand}.}

\begin{figure}[!htbp]
    \centering
    \includegraphics[width=\linewidth]{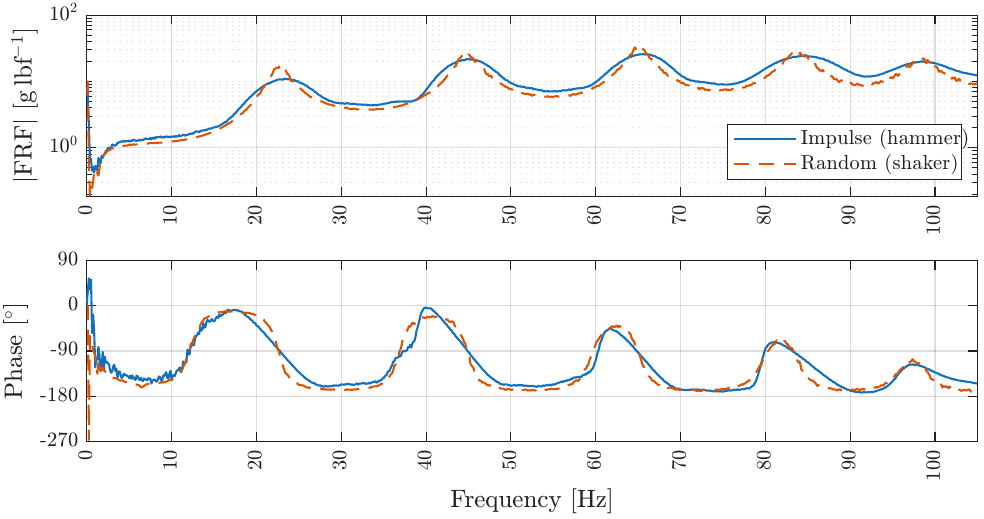}
    \caption{LANL 8-DoF system, undamaged configuration: \protect{RMS} accelerance magnitude over the eight measured masses (top) and {phase, in degrees, of the driving-point accelerance $H_{11}$ (bottom)} of the impulse and random records{, {over the 0--105~Hz band}}.}
    \label{fig:exp_frf}
\end{figure}

Two records of the undamaged system are analysed, chosen because they correspond to the two excitations that discriminated most and least between the methods in the numerical campaign and are the only two available in the dataset. The impulse record is acquired with an instrumented hammer at mass~1 and a uniform window, averaging ten impacts. {Conversely, the random record is acquired} with a 215 N electrodynamic shaker at mass~1 driven by a 6 V random signal, with a Hanning window and 40 averages \cite{Hemez2001}. In both cases, the force is measured by a PCB~204 transducer and the accelerations of the eight masses by Endevco 2251A-10 accelerometers, digitised by an HP~3566A analyser at 512~Hz over 8~s blocks of 4096 samples\footnote{The original LANL dataset description has a small typo, listing 500~Hz. The value 512~Hz is inferred from the stated block length and duration and agrees with the analyser relation $f_s = 2.56F_{\mathrm{span}}$ for a 200~Hz span.}.
The analyser stores the averaged $H_1$ accelerance FRF of every mass on 1600 lines from 0 to 200 Hz, with a spacing of 0.125 Hz, together with the coherence, the auto- and cross-spectra, and the last windowed time block. \Cref{fig:exp_frf} overlays the FRF magnitude over the eight channels and {the phase of the driving-point accelerance} of the two records.

\begin{table}[!htbp]
    \centering
    \caption{Nominal parameters of the LANL 8-DoF system in the undamaged configuration.}
    \label{tab:exp_nominal}
    \begin{tabular}{lcccccccc}
        \toprule
        Mass $j$ & 1 & 2 & 3 & 4 & 5 & 6 & 7 & 8 \\
        $m_j$ [g] & 559.3 & 419.4 & 419.4 & 419.4 & 419.4 & 419.4 & 419.4 & 419.4 \\
        \midrule
        Spring $j$ & 1 & 2 & 3 & 4 & 5 & 6 & 7 & \\
        $k_j$ [kN\,m$^{-1}$] & 56.7 & 56.7 & 56.7 & 56.7 & 56.7 & 56.7 & 56.7 & \\
        \bottomrule
    \end{tabular}
\end{table}

The identification procedure is similar to that presented in \cref{sec:num_system}. The FRF is restricted to the 5--130 Hz band, which excludes the rigid-body region, {and its 1001 lines at the native resolution of 0.125 Hz are decimated by two to 501 lines.}
The IRF required by DMD is recovered from the full 0--200 Hz FRF by the inverse Fourier transform and spans 3200 samples (8 s at an effective rate of 400 Hz), sufficient for the slowest mode, whose settling time is below 1 s using the reference damping ratios of both records. 
Model orders span {[14, 80]} in steps of two. The stabilisation thresholds between consecutive orders are {$\Delta f_n =$ 1\%}, {$\Delta \zeta_n =$ 5\%}, and MAC {= 0.98}. The absolute limits admit $\zeta_n$ between 0.1\% and 15\%.

\subsection{Impulse excitation}\label{sec:exp_impulse}
\begin{figure*}[!htbp]
    \centering
    \includegraphics[width=\textwidth]{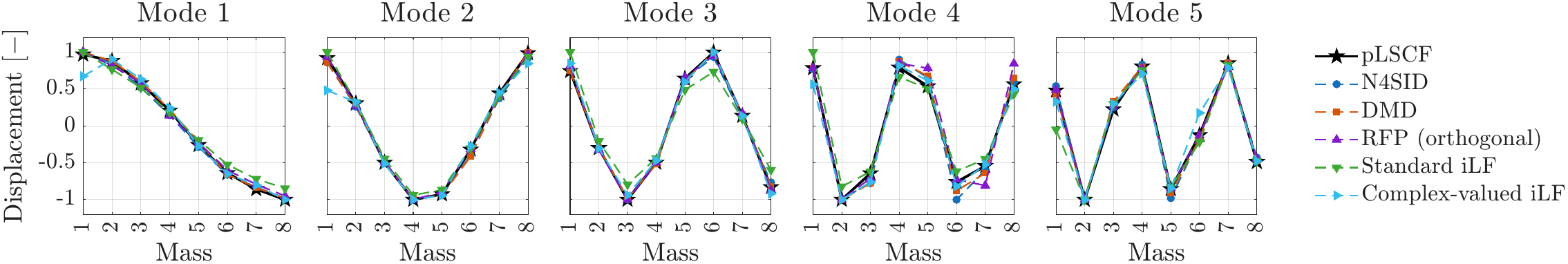}
    \caption{LANL 8-DoF system, impulse excitation: stabilised \protect{$\bm{\phi}_n$} of the {first five} elastic modes per identification method, sign-aligned and normalised to unit maximum amplitude, {overlaid on the shapes identified by {pLSCF} (black)}. Displacement refers to \textit{normalised modal amplitude}.}
    \label{fig:exp_impulse_shapes}
\end{figure*}

\begin{figure*}[!htbp]
    \centering
    \begin{minipage}[t]{0.48\textwidth}
        \centering
        \includegraphics[width=\linewidth]{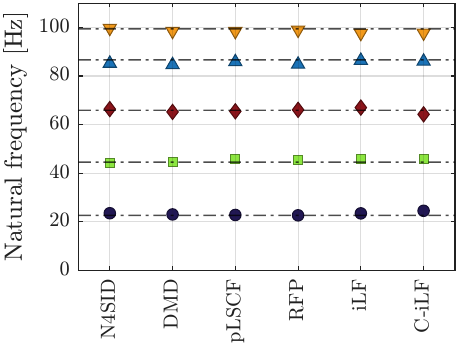}
        \subcaption{}\label{fig:exp_impulse_cmp_a}
    \end{minipage}\hfill
    \begin{minipage}[t]{0.48\textwidth}
        \centering
        \includegraphics[width=\linewidth]{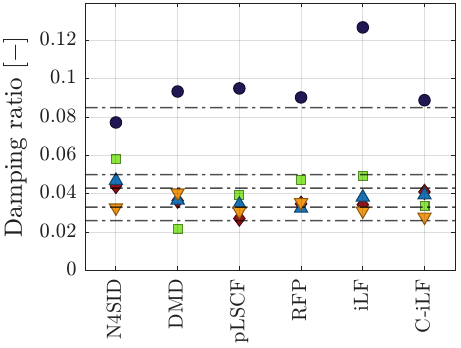}
        \subcaption{}\label{fig:exp_impulse_cmp_b}
    \end{minipage}\\[6pt]
    \begin{minipage}[t]{0.48\textwidth}
        \centering
        \includegraphics[width=\linewidth]{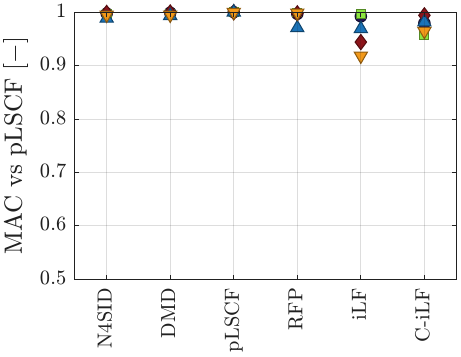}
        \subcaption{}\label{fig:exp_impulse_cmp_c}
    \end{minipage}\hfill
    \begin{minipage}[t]{0.48\textwidth}
        \centering
        \includegraphics[width=\linewidth]{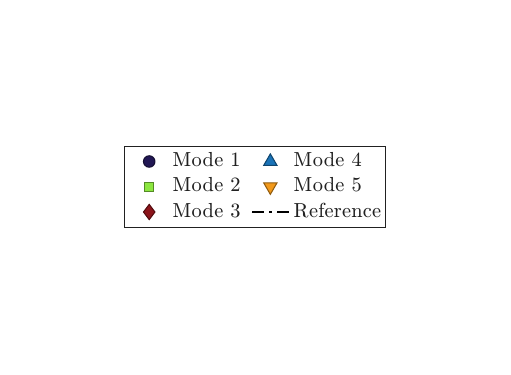}
        \subcaption{}\label{fig:exp_impulse_cmp_d}
    \end{minipage}
    \caption{LANL 8-DoF system, impulse excitation: stabilised (a) \protect{$f_n$}, (b) \protect{$\zeta_n$}, and (c) MAC values {against the {pLSCF} \protect{$\bm{\phi}_n$}}, per mode and method; dash-dotted lines mark the {reference values of \cref{tab:exp_imp}}. (d) Legend common to (a)--(c).}
    \label{fig:exp_impulse_cmp}
\end{figure*}

{The impulse record is examined first. \Cref{tab:exp_imp} lists the $f_n$ and $\zeta_n$ of the first five modes identified by the six methods, with the reference values of \cite{Hemez2001} and the relative difference from them. The reference comprises $f_n$ and $\zeta_n$ only, so the $\bm{\phi}_n$ are compared among the six methods, {with those of pLSCF taken as the common reference.} \Cref{fig:exp_impulse_shapes} overlays the $\bm{\phi}_n$ identified by the other five methods on those of {pLSCF}, and \cref{fig:exp_impulse_cmp} condenses the three quantities into one panel each, with the legend common to the panels in the fourth.}
For the C-iLF, the MAC between the complex shapes and their sign-based real representations ranges from {0.929 to 0.990} under impulse excitation and from {0.980 to 0.999} under random excitation.

\begin{table}[!htbp]
\centering
\caption{LANL 8-DoF system: identified \protect{$f_n$ [Hz] and $\zeta_n$ [\%]} of the first five modes per method {{under impulse excitation; the relative difference} from the reference, in \%, is given in brackets. The reference values are those of \cite{Hemez2001}.}}
\label{tab:exp_imp}
\small
\begin{tabular}{cccccccc}
\toprule
\multicolumn{8}{c}{\textit{Natural frequency [Hz]} -- {(Relative difference [\%])}} \\
\midrule
Mode & Reference & N4SID & DMD & pLSCF & RFP & iLF & C-iLF \\
\midrule
1 & 22.60 & 23.50 & 23.01 & 22.79 & 22.64 & 23.44 & {24.51} \\
 &  & (3.96) & (1.81) & (0.83) & (0.16) & (3.72) & {(8.44)} \\
2 & 44.50 & 44.19 & 44.44 & 45.65 & 45.42 & 45.94 & 45.97 \\
 &  & (-0.69) & (-0.12) & (2.59) & (2.07) & (3.24) & (3.30) \\
3 & 65.90 & 66.38 & 65.21 & 65.47 & 66.07 & {67.00} & {64.22} \\
 &  & (0.72) & (-1.05) & (-0.65) & (0.26) & {(1.67)} & {(-2.55)} \\
4 & 86.60 & 85.17 & 84.58 & 85.80 & 84.78 & 86.36 & {86.02} \\
 &  & (-1.65) & (-2.34) & (-0.93) & (-2.10) & (-0.27) & {(-0.67)} \\
5 & 99.40 & 99.72 & 98.48 & 98.42 & 98.95 & {97.63} & {97.77} \\
 &  & (0.32) & (-0.93) & (-0.99) & (-0.45) & {(-1.78)} & {(-1.64)} \\
\midrule
\multicolumn{8}{c}{\textit{Damping ratio [\%]} -- {(Relative difference [\%])}} \\
\midrule
Mode & Reference & N4SID & DMD & pLSCF & RFP & iLF & C-iLF \\
\midrule
1 & 8.50 & 7.73 & 9.34 & 9.51 & 9.04 & 12.69 & {8.89} \\
 &  & (-9.10) & (9.94) & (11.83) & (6.30) & (49.35) & {(4.56)} \\
2 & 4.30 & 5.81 & 2.17 & 3.94 & 4.74 & 4.91 & 3.37 \\
 &  & (35.01) & (-49.53) & (-8.34) & (10.12) & (14.16) & (-21.57) \\
3 & 3.30 & 4.41 & 3.64 & 2.71 & 3.47 & {3.43} & {4.10} \\
 &  & (33.63) & (10.33) & (-17.95) & (5.28) & {(3.83)} & {(24.10)} \\
4 & 5.00 & 4.69 & 3.66 & 3.45 & 3.24 & 3.82 & {3.93} \\
 &  & (-6.24) & (-26.76) & (-31.10) & (-35.19) & (-23.64) & {(-21.41)} \\
5 & 2.60 & 3.27 & 4.05 & 3.10 & 3.55 & {3.11} & {2.79} \\
 &  & (25.66) & (55.78) & (19.07) & (36.37) & {(19.54)} & {(7.29)} \\
\bottomrule
\end{tabular}
\end{table}

{The $f_n$ in \cref{tab:exp_imp} lie within 4\% of the reference for every method and mode, with one exception: the first mode of the C-iLF, at {24.51~Hz (8.4\% above the reference)}. On modes 2 to 5, the C-iLF lies within 3.3\% of the reference and the standard iLF within 3.2\%. The other four methods lie within 4.0\% (N4SID, mode 1), 2.6\% (pLSCF, mode 2), 2.3\% (DMD, mode 4), and 2.1\% (RFP, mode 4). The $\zeta_n$ separate the methods more than the $f_n$ do. {On the first mode, the standard iLF is the furthest from the reference of 8.5\%, at 12.7\%, a difference of 49\%, whereas the C-iLF returns 8.9\%, the closest value of the six methods, and the other four lie within 12\%. On modes 2 to 5, the two iLF variants stay within {about} 24\% of the reference, against 31\% for pLSCF, 35\% for N4SID, 36\% for the RFP, and 56\% for DMD.} The damping of the experimental case study arises from Coulomb friction, whose equivalent viscous ratio depends on the vibration amplitude. Part of this spread may therefore reflect the different weight that each estimator gives to the decaying portion of the averaged record, rather than estimator error alone.}

{All six methods recover the five $\bm{\phi}_n$ of the impulse record. {With the pLSCF shapes as reference, the MAC of N4SID, DMD, and the RFP lies between 0.971 and 0.999 over the five modes, that of the C-iLF between 0.957 and 0.994, and that of the standard iLF between 0.918 and 0.996.}
{Mode 2 carries the lowest MAC of the C-iLF,}
and the overlays of \cref{fig:exp_impulse_shapes} locate the difference at mass 1. {The C-iLF places that component at 0.48 of the maximum amplitude, pLSCF at 0.92, the other three established methods at 0.86 to 0.93, and the standard iLF at 1.00. On mode 1 the component on mass 1 is 0.67 for the C-iLF and 0.97 to 1.00 for the other five methods, which leaves the MAC at 0.980. In these two modes, the C-iLF departs from the consensus, and the component in question lies on mass 1, the one that carries the shaker attachment hardware. Modes 3 and 5 separate the standard iLF from the rest: on mode 3 its component on mass 1 reads 1.00 against 0.74 for pLSCF, and on mode 5 the same component reads {-0.05} against 0.48, so that its MAC falls to 0.944 and 0.918. On mode 4 the RFP and the standard iLF read 0.971 and 0.969, and the C-iLF 0.981; on mode 5 the C-iLF reads 0.964, its component on mass 6 being 0.18 against {-0.12} for pLSCF.}}

{\Cref{fig:exp_impulse_cmp} visualises the differences between the methods reported above. In \cref{fig:exp_impulse_cmp_a}, the markers of all methods sit on or close to the {dash-dotted reference lines}. The exception is the first-mode marker of the C-iLF, which lies {1.9~Hz above} its line and is the only visible outlier of the panel. In \cref{fig:exp_impulse_cmp_b}, {the first-mode marker of the standard iLF stands well above the 8.5\% reference line and that of the C-iLF is the closest to it}, while the markers of modes 2 to 5 scatter on both sides of their lines for every method; the lowest values of modes 2 and 4 belong to DMD and to the RFP. \Cref{fig:exp_impulse_cmp_c} reports the MAC against the {pLSCF} shapes, whose own markers sit at unity by construction. {{The N4SID-, DMD-, and RFP-derived} MAC values fall between 0.971 and 0.999, and those of the C-iLF between 0.957 and 0.994, with mode 2 lowest. The two markers below 0.95 belong to the standard iLF on mode 3 (0.944) and on mode 5 (0.918).}}

\subsection{Random excitation}
\label{sec:exp_random}

\begin{figure*}[!htbp]
    \centering
    \includegraphics[width=\textwidth]{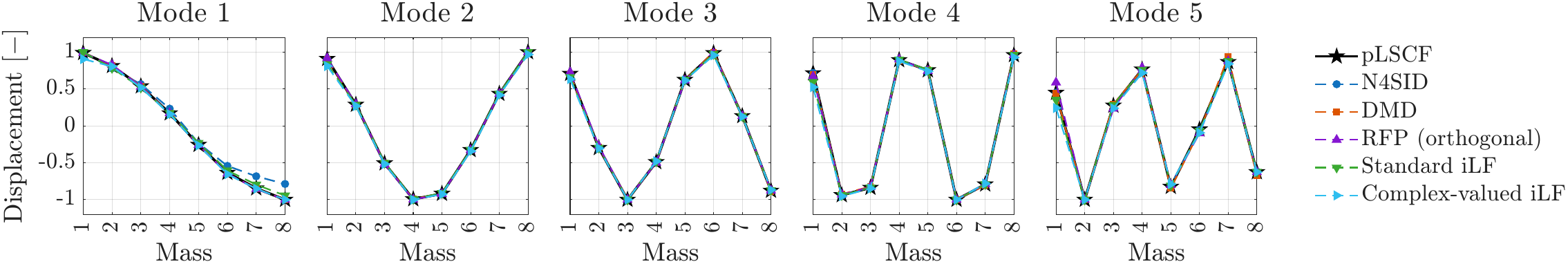}
    \caption{LANL 8-DoF system, random excitation: stabilised \protect{$\bm{\phi}_n$} of the {first five} elastic modes per identification method, sign-aligned and normalised to unit maximum amplitude, {overlaid on the shapes identified by {pLSCF} (black)}.}
    \label{fig:exp_random_shapes}
\end{figure*}

\begin{figure*}[!htbp]
    \centering
    \begin{minipage}[t]{0.48\textwidth}
        \centering
        \includegraphics[width=\linewidth]{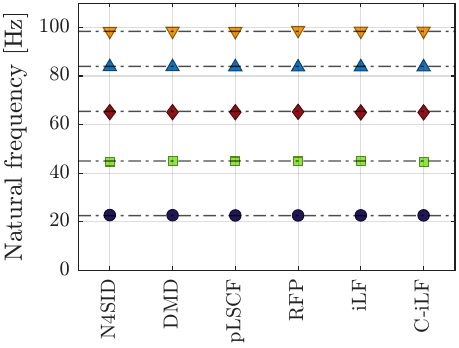}
        \subcaption{}\label{fig:exp_random_cmp_a}
    \end{minipage}\hfill
    \begin{minipage}[t]{0.48\textwidth}
        \centering
        \includegraphics[width=\linewidth]{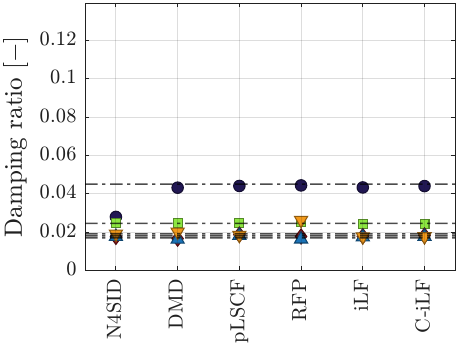}
        \subcaption{}\label{fig:exp_random_cmp_b}
    \end{minipage}\\[6pt]
    \begin{minipage}[t]{0.48\textwidth}
        \centering
        \includegraphics[width=\linewidth]{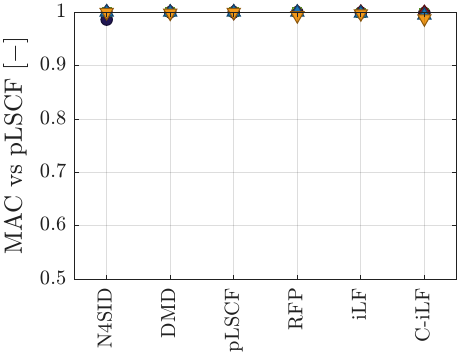}
        \subcaption{}\label{fig:exp_random_cmp_c}
    \end{minipage}\hfill
    \begin{minipage}[t]{0.48\textwidth}
        \centering
        \includegraphics[width=\linewidth]{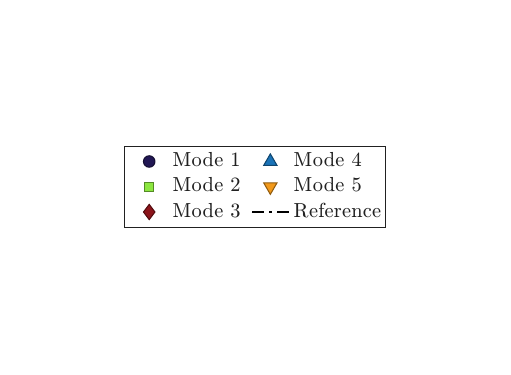}
        \subcaption{}\label{fig:exp_random_cmp_d}
    \end{minipage}
    \caption{LANL 8-DoF system, random excitation: stabilised (a) \protect{$f_n$}, (b) \protect{$\zeta_n$}, and (c) MAC values {against the {pLSCF} \protect{$\bm{\phi}_n$}}, per mode and method; dash-dotted lines mark the {reference values of \cref{tab:exp_rand}}. (d) Legend common to (a)--(c).}
    \label{fig:exp_random_cmp}
\end{figure*}

\Cref{tab:exp_rand} lists the $f_n$ and $\zeta_n$ with the reference identified at the same drive level in \cite{Hemez2001}. \Cref{fig:exp_random_shapes} overlays the $\bm{\phi}_n$ identified by the other five methods on those of {pLSCF}, and \cref{fig:exp_random_cmp} condenses the findings into a single figure.

\begin{table}[!htbp]
\centering
\caption{LANL 8-DoF system: identified \protect{$f_n$ [Hz] and $\zeta_n$ [\%]} of the first five modes per method {under random excitation; the relative difference from the reference, in \%, is given in brackets. The reference values are those of \cite{Hemez2001} at the same drive level.}}
\label{tab:exp_rand}
\small
\begin{tabular}{cccccccc}
\toprule
\multicolumn{8}{c}{\textit{Natural frequency [Hz]} -- {(Relative difference [\%])}} \\
\midrule
Mode & Reference & N4SID & DMD & pLSCF & RFP & iLF & C-iLF \\
\midrule
1 & 22.50 & 22.74 & 22.68 & 22.58 & 22.58 & 22.62 & 22.62 \\
 &  & (1.09) & (0.80) & (0.35) & (0.35) & (0.52) & (0.52) \\
2 & 45.00 & 44.79 & 44.87 & 44.82 & 44.82 & 44.87 & {44.73} \\
 &  & (-0.47) & (-0.29) & (-0.40) & (-0.41) & (-0.29) & {(-0.59)} \\
3 & 65.40 & 65.12 & 65.11 & 65.08 & 65.25 & 65.00 & {65.02} \\
 &  & (-0.43) & (-0.44) & (-0.49) & (-0.23) & (-0.61) & {(-0.58)} \\
4 & 84.00 & 83.77 & 83.75 & 83.72 & 83.64 & 83.71 & 83.70 \\
 &  & (-0.27) & (-0.30) & (-0.34) & (-0.43) & (-0.34) & (-0.36) \\
5 & 98.40 & 98.47 & 98.51 & 98.41 & 98.86 & 98.55 & 98.54 \\
 &  & (0.07) & (0.11) & (0.01) & (0.47) & (0.15) & {(0.15)} \\
\midrule
\multicolumn{8}{c}{\textit{Damping ratio [\%]} -- {(Relative difference [\%])}} \\
\midrule
Mode & Reference & N4SID & DMD & pLSCF & RFP & iLF & C-iLF \\
\midrule
1 & 4.50 & 2.79 & 4.32 & 4.41 & 4.44 & 4.33 & 4.40 \\
 &  & (-37.99) & (-4.03) & (-2.02) & (-1.41) & (-3.76) & (-2.19) \\
2 & 2.45 & 2.50 & 2.48 & 2.49 & 2.51 & 2.42 & {2.41} \\
 &  & (1.87) & (1.24) & (1.61) & (2.61) & (-1.21) & {(-1.56)} \\
3 & 1.90 & 1.75 & 1.66 & 1.86 & 1.77 & 1.78 & {1.82} \\
 &  & (-7.88) & (-12.88) & (-1.90) & (-6.96) & (-6.19) & {(-4.37)} \\
4 & 1.70 & 1.76 & 1.62 & 1.82 & 1.63 & 1.74 & 1.76 \\
 &  & (3.43) & (-4.91) & (6.78) & (-4.28) & (2.28) & (3.72) \\
5 & 1.80 & 1.91 & 2.01 & 1.84 & 2.62 & 1.76 & {1.76} \\
 &  & (5.85) & (11.50) & (2.23) & (45.63) & (-2.27) & {(-2.05)} \\
\bottomrule
\end{tabular}
\end{table}

{The $f_n$ in \cref{tab:exp_rand} lie within 1.1\% of the reference for every method and mode, and within 0.61\% on modes 2 to 5. The C-iLF differs from the reference by 0.52\% on the first mode and by {0.15\% to 0.59\%} on modes 2 to 5, in line with pLSCF, DMD, and the standard iLF, whereas N4SID reaches 1.09\% on the first mode. The six methods return the same $f_n$ to within 0.7\% of one another. The residual differences from the reference, which have the same sign for every method on each mode, are therefore differences between two identifications of the same testbed rather than between estimators. The $\zeta_n$ are about half those of the impulse record. The C-iLF returns {4.4\%, 2.4\%, 1.8\%, 1.8\%, and 1.8\%, against 8.9\%, 3.4\%, 4.1\%, 3.9\%, and 2.8\% under the impulse, a ratio between 1.4 and 2.3}; the two references of \cref{tab:exp_imp,tab:exp_rand} give 1.4 to 2.9. The shaker record was acquired at the highest drive level of the campaign, 6~V, whereas the hammer response decays towards zero within each averaged block. 
Hence, the lower equivalent viscous damping of the random record is consistent with friction damping,
which is documented as level-dependent also in \cite{Hemez2001}. Against the reference at the same drive level, the C-iLF lies within {4.4\%} on every mode, the narrowest band of the six methods. The standard iLF stays within 6.2\%, pLSCF within 6.8\%, and DMD within 12.9\%. N4SID understates the damping of the first mode by 38.0\%, and the RFP overstates that of mode 5 by 45.6\%.}

{All six methods again recover the five $\bm{\phi}_n$, and the overlays of \cref{fig:exp_random_shapes} lie closer to one another than under the impulse. {The MAC against the pLSCF shapes is at least 0.986 for every method and mode, and at least 0.994 outside {two cases: the C-iLF on mode 5 (0.988) and} N4SID on mode 1 {(0.986)}, whose component on mass 8 is {-0.79} against {-1.00} for pLSCF. The C-iLF lies between 0.988 and 0.999, with its lowest values on modes 4 and 5, where it places mass 1 at 0.53 and 0.24 against 0.71 and 0.45 for pLSCF; on mode 5 the RFP places the same component at 0.59, for a MAC of 0.994.}}

In \cref{fig:exp_random_cmp_a}, the markers of the six methods coincide with the reference lines at the scale of the panel. In \cref{fig:exp_random_cmp_b}, the markers of every method sit on their lines with two exceptions: the first-mode marker of N4SID (2.8\%) lies below the 4.5\% line, and the mode-5 marker of the RFP (2.6\%) above the 1.8\% line. In \cref{fig:exp_random_cmp_c}, {every marker lies above 0.98, and all but the mode-1 marker of N4SID and the mode-5 marker of the C-iLF are above 0.99.} Under the excitation closest to operational practice, the six methods therefore return the same $f_n$ and $\bm{\phi}_n$, and the C-iLF is the method closest to the reference damping.

{The experimental case therefore confirms the numerical findings on two counts. First, the C-iLF recovers the first five modes of both records. Its $f_n$ lie within 0.6\% of the reference identified at the same drive level under random excitation and, under the impulse, within 3.3\% on modes 2 to 5, with a deviation of {8.4\%} on the first mode. {Its $\bm{\phi}_n$ agree with those of pLSCF to a MAC of at least 0.988 under random excitation and of 0.957 to 0.994 under the impulse. There, the C-iLF places mass 1 of the second mode at about half the amplitude returned by the other methods. Second, its $\zeta_n$ lie within 4.4\% of the reference under random excitation, the narrowest band of the six methods, and within {about} 24\% under the impulse. There, every method departs from the reference by 4\% to 56\%; the first mode carries the largest difference of the standard iLF, whereas the C-iLF returns the closest estimate of its damping.}}

\section{Conclusions\label{sec:conc}}

This work has introduced the complex-valued formulation of the improved Loewner Framework (iLF) as a complete procedure for experimental modal analysis. The procedure comprises the tangential interpolation of the {measured {Frequency Response Functions (FRFs)}}, the partitioning of the data, the realisation, and the extraction of the modal parameters. The complex-valued partition operates on the measured samples as they are, lowers the computational burden of the realification, and preserves the diagonal decay of the Cauchy factor on which order detection rests. The complex-valued formulation therefore reduces the pencil dimensions by omitting conjugate augmentation, while also removing the transformation to real arithmetic.
The main findings of this work are as follows:

\begin{itemize}
    \item On the {{6-Degree-of-Freedom (DoF)}} numerical benchmark, the complex-valued iLF (C-iLF) matches the accuracy of the established methods {wherever the noise does not corrupt the FRF beyond use:}
    \begin{itemize}
    \item Under impulse excitation, the analytical parameters are reproduced to {numerical precision};
    \item Under swept-sine excitation, all damping errors remain below {1\%};
    \item Under random excitation, the C-iLF, {the polyreference Least-Squares Complex Frequency-domain method (pLSCF), and the Rational Fraction Polynomial (RFP)} are the only methods that bound the damping error by {5\%} on all six modes, and the C-iLF returns {frequencies among the most accurate} on modes 2 to 6;
    \item The full 35-order identification sweep completes in {1.1 to 1.5~s}, {no slower than the standard iLF on three of the four inputs};
    \item {Benchmarked against the analytical truth, {the C-iLF recovers every mode for every {{{signal-to-noise ratio}}} on the $H_1$-estimated inputs, with frequencies within 0.6\% and {Modal Assurance Criterion (MAC)} values of at least 0.98;}}
    \item {On the same inputs, the damping errors on modes 2 to 6 are comparable to those of {pLSCF.}}
    \end{itemize}
\item {On the {Los Alamos National Laboratory (LANL)} {8-DoF} benchmark, the first five modes of both records are recovered, with natural frequencies within 0.6\% of the reference identified at the same drive level under random excitation and, under impulse excitation, within 3.3\% for modes 2 to 5, with a deviation of {8.4\%} for the first mode:}
    
    \begin{itemize}
    \item {{The mode shapes agree with those of pLSCF to a MAC of at least 0.988 under random excitation and of 0.957 to 0.994 under the impulse, with the lowest value on mode 2;}}
    \item {{The damping ratios lie within 4.4\% of the random reference, the narrowest band of the field, and within {about} 24\% of the impulse reference, where every method departs from it by 4\% to {56\%.}}}
    \end{itemize}
\end{itemize}

{Given the above, the authors suggest the C-iLF over the standard iLF and over the other methods in cases with (at least partially) well-separated modes and clearly distinguishable FRF peaks.}
Future work will extend the benchmark to vibration-based damage detection and to the dependence of the identified damping on the excitation level. The method will also be applied to multiple-input data, and the uncertainty of the complex-valued modal parameters will be investigated.

\section*{{\small Author Contributions}}
\noindent {\small {Conceptualisation, G.D., M.C.; methodology, G.D.; software, G.D., {M.C.;} validation, M.C., G.D.; formal analysis, G.D.; investigation, G.D.; resources, G.D., M.C., A.M.; data curation, G.D.; writing---original draft preparation, G.D.; writing---review and editing, G.D., M.C., A.M.; visualisation, G.D.; project administration, G.D.; funding acquisition, G.D., {A.M.}.}}

\section*{{\small Declaration of competing interest}}
\noindent {\small The authors declare that they have no known competing financial interests or personal relationships that could have appeared to influence the work reported in this paper.}

\section*{{\small Funding}}
\noindent {\small
The first author is supported by grant JDC2024-055593-I funded by {MICIU/AEI/10.13039/501100011033} and by ESF+. This work has been supported by project PID2024-162024OB-I00 funded by MICIU/AEI/10.13039/501100011033 and by ERDF, EU.}

\section*{{\small Data availability}}\phantomsection\label{sec:data_availability}
{\small 
The complex-valued partitioning implementation of the improved Loewner Framework  (Data file 1) used in this work is openly available from the Zenodo repository at \url{https://doi.org/10.5281/zenodo.24756623}, and the identification results and numerical dataset (Data file 2) supporting this study are openly available from the Zenodo repository at \url{https://doi.org/10.5281/zenodo.24777748}. In addition, this study used third-party experimental data (Los Alamos National Laboratory 8-Degree-of-Freedom system -- Data file 3) that the authors do not have permission to share\footnote{As of the writing of this article (21 October 2026), the {dataset} is no longer available from the LANL website (\url{https://www.lanl.gov/projects/national-security-education-center/engineering/ei-software-download/index.php}). The data used in this study were retrieved on 15 May 2023.}.

This work contains the following underlying data:
\begin{itemize}
    \item Data file 1. A tutorial for the complex-valued partitioning version of the improved Loewner Framework for modal analysis;
    \item Data file 2. Data supporting: Complex-valued data partitioning for experimental modal analysis with the Loewner Framework;
    \item Data file 3. Los Alamos National Laboratory 8-Degree-of-Freedom system dataset. 
\end{itemize}
Data file 1 is available under the terms of the [GNU General Public License v3.0 (GPL-3.0)], and data file 2 is available under the terms of the [Creative Commons Attribution 4.0 International (CC BY 4.0)] licence, except the identification routines in its folder \texttt{Numerical/lib}, which are available under the terms of the [GNU General Public License v3.0 (GPL-3.0)].}

\section*{{\small Acknowledgements}}
{\small The authors would like to thank the Los Alamos National Laboratory and the authors of \cite{Hemez2001} for making the experimental data openly accessible. {In addition, the authors would like to thank} Mr Mikel Janices Chamizo, former student at UC3M, who was responsible for designing the preliminary implementation of the method presented here.
The Department of Aerospace Engineering at the Universidad Carlos III de Madrid has been accredited as a Unit of Excellence ``María de Maeztu'', a distinction awarded by the Spanish State Research Agency for the period {01/01/2026--31/12/2031}.}

\appendix
\section{Numerical case study system matrices}
\label{app1}
The mass and stiffness matrices $\mathbf{M}$ and $\mathbf{K}$ of the numerical system of \cref{sec:num_system} are shown in \cref{eq:num_M,eq:num_K}, respectively.
\begin{equation}
    \mathbf{M} =
    \begin{bmatrix}
        10 & 0 & 0 & 0 & 0 & 0 \\
        0 & 12 & 0 & 0 & 0 & 0 \\
        0 & 0 & 9 & 0 & 0 & 0 \\
        0 & 0 & 0 & 14 & 0 & 0 \\
        0 & 0 & 0 & 0 & 8 & 0 \\
        0 & 0 & 0 & 0 & 0 & 11
    \end{bmatrix} \mathrm{kg},
    \label{eq:num_M}
\end{equation}
\begin{equation}
    \mathbf{K} =
    \begin{bmatrix}
        \phantom{-}1.7932 & -1.0301 & 0 & 0 & 0 & 0 \\
        -1.0301 & \phantom{-}1.6558 & -0.6257 & 0 & 0 & 0 \\
        0 & -0.6257 & \phantom{-}1.8085 & -1.1827 & 0 & 0 \\
        0 & 0 & -1.1827 & \phantom{-}1.8924 & -0.7096 & 0 \\
        0 & 0 & 0 & -0.7096 & \phantom{-}1.6253 & -0.9157 \\
        0 & 0 & 0 & 0 & -0.9157 & \phantom{-}0.9157
    \end{bmatrix} \mathrm{MN\,m^{-1}}.
    \label{eq:num_K}
\end{equation}

\bibliographystyle{elsarticle-num}

\end{document}